\documentclass[11pt]{article}

\usepackage{cite}
\usepackage[letterpaper,margin=1in]{geometry}
\usepackage{graphicx}
\usepackage{amsmath}
\usepackage[T1]{fontenc}

\usepackage{caption}
\usepackage{float}
\usepackage{enumitem}
\setlist[itemize]{leftmargin=1.4em,itemsep=2pt,topsep=3pt}
\usepackage{textcomp}
\usepackage{gensymb}
\usepackage[hidelinks]{hyperref}
\usepackage{xcolor}
\usepackage{titlesec}
\definecolor{h1}{HTML}{1F3864}
\definecolor{h2}{HTML}{2E75B6}
\definecolor{newcontent}{HTML}{0000FF}
\titleformat{\section}{\color{black}\large\bfseries}{\thesection.}{0.5em}{}
\titleformat{\subsection}{\color{black}\normalsize\bfseries}{\thesubsection}{0.5em}{}
\usepackage{newtxtext,newtxmath}

\graphicspath{{figs/}}

\newcommand{\bi}[2]{\item \textbf{#1} #2}

\title{\vspace{-1.5em}\bfseries Where Did the Particles Come From? Hydrodynamic Controls on Particle-Source Attribution in Long Island Sound }

\author{%
Leyun Feng\textsuperscript{1},\;
Jinkun Ni\textsuperscript{2},\;
and Sunghwan ``Sunny'' Jung\textsuperscript{1,*}\\[0.4em]
\normalsize\itshape
\textsuperscript{1}Department of Biological and Environmental Engineering,
Cornell University, Ithaca, NY 14853, USA\\
\normalsize\itshape
\textsuperscript{2}Department of Mathematics, University of Illinois
Urbana--Champaign, Champaign, IL 61820, USA\\[0.3em]
\normalfont\normalsize\textsuperscript{*}Corresponding author: sj737@cornell.edu}
\date{\small{\today}}

\usepackage{pdfpages}
\begin{document}
\maketitle

\section*{Abstract}
Long Island Sound (LIS) is a semi-enclosed, tidally dominated estuary characterized by a pronounced spatial asymmetry, with relatively weak circulation in central LIS and energetic tidal exchange in eastern LIS, particularly near The Race. Using hourly NECOFS FVCOM surface velocities, we simulated passive particles released from six Connecticut shoreline locations and quantified their source-dependent transport. Central LIS sources such as Stratford remained strongly anisotropic and tide-aligned, whereas eastern LIS sources such as Niantic experienced greater cross-sound spreading and more isotropic dispersion near The Race. A persistent, topographically anchored backward Finite Time Lyapunov Exponent (FTLE) ridge network identified the eastern entrance as a stable mixing gateway, and trajectory-averaged FTLE was consistently higher for the three eastern sources than for the three central sources. Month-specific forcing and inertial effects modified dispersion without overturning this geographic hierarchy, while matched 2025--2026 simulations reproduced the same source-location trend.
Bayesian inversion of the forward particle ensembles revealed a clear geographic pattern in source attribution. Western nearshore detections retained a strong Bridgeport signature, whereas detections farther east were distributed among multiple possible sources and showed stronger north--south differences. This geographic transition is consistent with stronger stretching and cross-sound redistribution near The Race, which can increase overlap among particles originating from different sources and reduce source discrimination. Together, these results link particle dispersal and Lagrangian stretching to inverse source attribution. Nearshore detection geography provides a useful baseline, while tidal phase, FTLE, flow state, and physics-guided features can further improve source tracking.

\medskip
\noindent\textit{Keywords:} Long Island Sound; estuarine plastic particle transport; Lagrangian particle tracking; finite-time Lyapunov exponent; tidal dispersion; source-location dependence.

\section{Introduction}
Long Island Sound (LIS) is a semi-enclosed tidal estuary between Connecticut and Long Island, connecting western metropolitan waterways to the coastal Atlantic through a narrow eastern entrance near The Race \cite{latimer2013long,gay2004exchange}. The Sound receives freshwater primarily from rivers entering along its northern shore and exchanges ocean water with adjacent shelf waters, with particularly energetic tidal and subtidal exchange occurring through The Race \cite{gay2004exchange,codiga2007residual}. Its watershed extends over more than 16,000 square miles across six states and encompasses a highly urbanized region \cite{zhai2016prediction}. The shoreline supports commercial and recreational fisheries, navigation, tourism, ports, and other working-waterfront activities \cite{weigold2014socioeconomic}. Recent observations demonstrate that microplastics and anthropogenic microfibers occur throughout the surface waters of the East River and LIS, with spatially heterogeneous concentrations and pollution hotspots near major river mouths \cite{miller2024microplastic}. Microplastics have also been documented in LIS water, sediment, marine snow, and commercially and ecologically important eastern oysters \cite{mladinich2023relationship}.
Marine plastic pollution is supplied largely from land-based sources and transported through coastal waters before entering the open ocean \cite{jambeck2015plastic,law2010plastic,cozar2014plastic}. For LIS, potential inputs include its densely developed watershed and river systems, urban runoff, and exchange with the East River and New York Harbor \cite{zhai2016prediction,werbowski2021stormwater,blumberg1997estimates,gay2004exchange}. Estuaries are therefore critical transition zones where plastics can be retained, fragmented, buried, or exported depending on circulation, tides, shoreline geometry, and particle properties \cite{andrady2011microplastics,browne2011accumulation,vansebille2020physical}. In LIS, the practical question is not only whether particles eventually leave for the shelf, but whether they remain in the central Sound, repeatedly move along the Connecticut--Long Island axis, or reach the energetic eastern gateway near The Race. Predicting the fate of floating and near-surface plastic particles is especially difficult because transport depends simultaneously on tidal forcing, unresolved diffusion, wind and wave effects, and size- or density-dependent particle behavior \cite{khatmullina2017settling,khatmullina2019transport,bigdeli2022lagrangian,critchell2016modelling}.

This transport problem is closely tied to the distinctive hydrodynamics of LIS. Previous studies show that the semidiurnal M2 tide is the dominant oscillatory component of both sea level and velocity, making tidal sloshing a first-order control on along-sound exchange \cite{bennett2010tides}. The unstructured-grid FVCOM framework is well suited for such estuarine domains because it resolves complex coastlines, channels, and bathymetric constrictions \cite{chen2003unstructured,chen2007finite}. More generally, lateral boundaries and bathymetric heterogeneity can organize transport by anchoring coherent barriers and creating spatially heterogeneous mixing \cite{fang2018influence,fang2019transport}. In LIS, the narrow eastern entrance near The Race concentrates tidal exchange and enhances shear, suggesting that central-LIS and eastern-LIS sources may experience fundamentally different dispersal regimes. At the same time, floating plastic particles respond to surface-layer currents that vary with season and short-term forcing, potentially altering both the magnitude of spreading and the balance between east–west tidal motion and north–south cross-sound exchange \cite{vansebille2020physical,bigdeli2022lagrangian,liang2021subsurface,fribance2013residual}. Recent estuarine modeling studies have further shown that microplastic pathways can depend strongly on source location, tidal stage, and wind–tide coupling \cite{sousa2021modelling,sousa2026wind,huang2025delaware,kaimathuruthy2026physical}. This motivates a comparison in which the same six release sources are examined across four seasonal windows (i.e., winter, spring, summer, and fall) allowing month-to-month differences to be interpreted relative to the persistent LIS circulation structure.

Lagrangian particle tracking provides a natural framework for this comparison because it can represent source-dependent pathways, residence times, and accumulation patterns under time-varying flows \cite{maximenko2012pathways,gorman2020predicting,bigdeli2022lagrangian,kaimathuruthy2025modelling,ullman2006trajectory}. Existing studies also show that coastal plastic accumulation is strongly shaped by beaching, resuspension, topography, and time-dependent forcing \cite{critchell2016modelling,ricker2021lagrangian}. However, for LIS specifically, a key unresolved question is whether particles released from central Connecticut shoreline sources, such as Stratford, remain largely retained within a tide-sloshing regime, whereas particles released from eastern-LIS sources are more rapidly stretched and redistributed by the energetic eastern entrance. This contrast between central- and eastern-LIS transport regimes has not been systematically isolated within a consistent framework using the same release protocol, dispersion metrics, and hydrodynamic processing. This spatial contrast also raises an inverse question: how much information about particle origin is retained after transport, and where does hydrodynamic redistribution make different sources difficult to distinguish from nearshore detections? To identify the dynamical structures that organize this redistribution, Lagrangian coherent structures provide a framework for detecting material barriers, attracting ridges, and transport corridors in unsteady flows \cite{haller2000lagrangian,shadden2005definition,haller2015lagrangian,peacock2010introduction}. Finite-Time Lyapunov Exponent (FTLE) and related Lyapunov diagnostics have been used to reveal coherent mixing structures in geophysical flows and to forecast short-term changes in environmental pollution patterns \cite{dovidio2004mixing,olascoaga2012forecasting}. More recently, FTLE analysis has been applied to biological and bio-inspired flows to identify attracting and repelling coherent structures that organize particle transport, entrainment, and mixing \cite{wu2024coherent,fu2026vortex}. In this study, backward FTLE ridges are used to test whether the persistent shear zone near The Race acts as an attracting skeleton for LIS surface transport, rather than treating transport throughout the Sound as spatially uniform.

Although quasi-passive particle tracking provides a first-order hydrodynamic framework, real floating plastics may deviate from ideal passive tracers because of buoyancy, size, windage, wave effects, and inertia \cite{maxey1983equation,beronvera2019building,beronvera2015dissipative,olascoaga2020observation,sudharsan2016lagrangian}. Recent reviews distinguish passive advection from particle dynamics with finite response time, in which density contrast and inertial effects can produce preferential concentration, altered dispersion, and departures from fluid trajectories \cite{hallersapsis2008where,balachandar2010turbulent,brandt2022particle,bec2024statistical}. For ocean microplastics, these effects can interact with surface waves and other near-surface processes \cite{dibenedetto2022enhanced,sutherland2023toward,dibenedetto2026fluid,clark2023dispersion,sunberg2024parametric}. We therefore use the quasi-passive approximation to isolate the relative roles of semidiurnal tides, month-specific surface-layer variability, and release location along the Connecticut shoreline, while treating particle inertia as a sensitivity analysis that tests when finite particle response modifies the resulting dispersion rather than replacing the primary hydrodynamic comparison.

Here, we combine hourly NECOFS FVCOM surface velocities, Lagrangian particle tracking, directional dispersion metrics, backward FTLE analysis, and Bayesian inversion of forward source-to-detection transitions. The forward simulations quantify how release location controls particle-cloud geometry and how this geographic dependence is modulated by month-specific forcing and tidal phase at release. Backward FTLE fields and trajectory-sampled FTLE are then used to examine whether the transition from anisotropic central-LIS transport to broader eastern-LIS dispersion is associated with the persistent mixing structure near The Race. The forward particle ensembles are further inverted under equal source priors to determine how much information about particle origin is retained by nearshore detection geography and where stronger mixing limits source discrimination. Particle inertia and matched 2025–2026 simulations are treated as sensitivity and robustness tests of this primary geographic pattern. Together, this framework connects source-dependent particle dispersion, Lagrangian mixing, and inverse source attribution, providing a hydrodynamic basis for LIS monitoring and mitigation strategies.

\section{Materials and Methods}
\subsection{Study domain and hydrodynamic data}
\begin{figure}[h]
  \centering
  \includegraphics[width=1\textwidth]{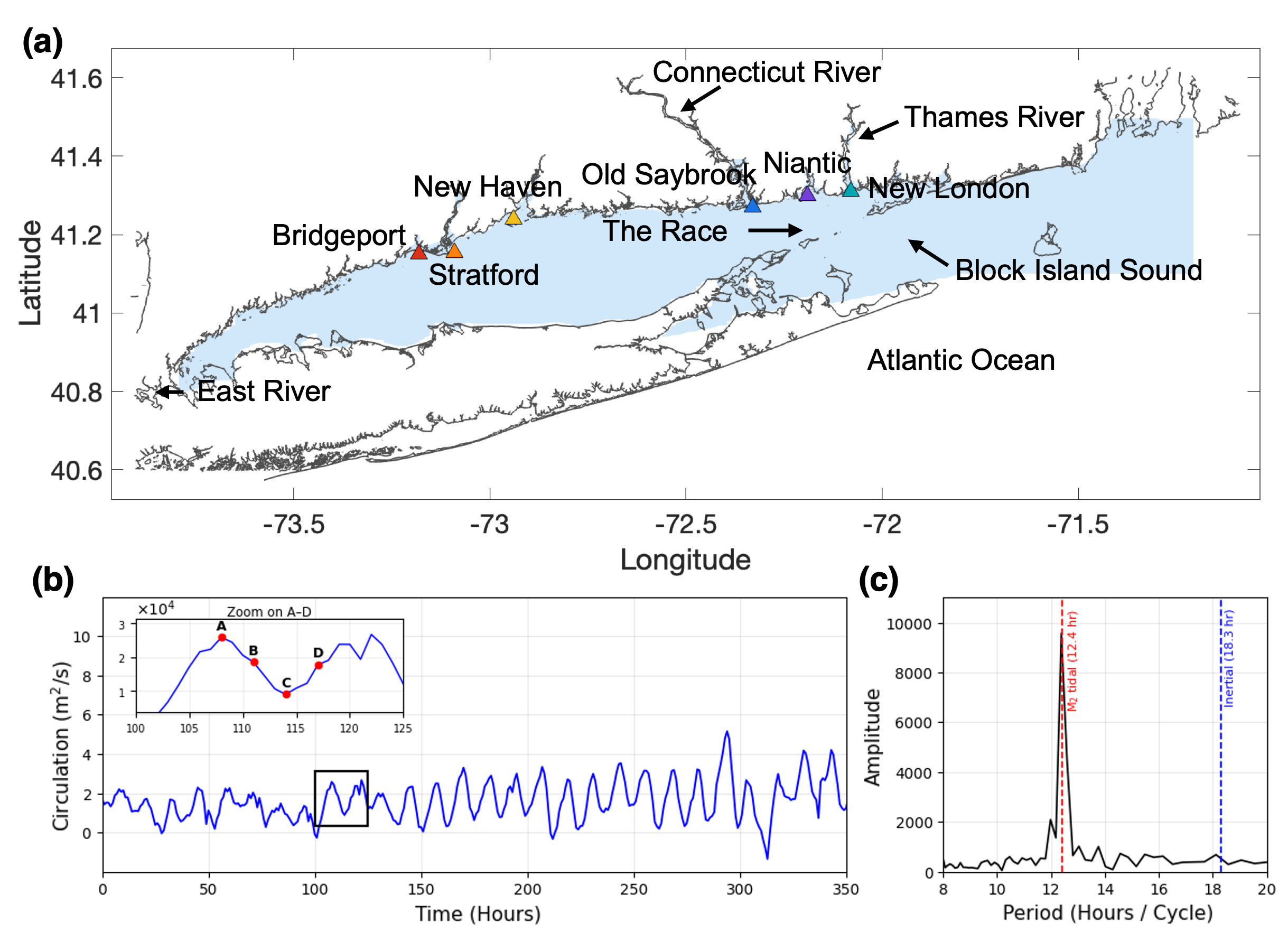}
  \caption{\textit{Study domain and tidal forcing in LIS.} (a) LIS domain showing the six particle-release sites, the $>5$ km offshore mask, The Race, East River, Connecticut River, Thames River, Block Island Sound, and the Atlantic Ocean. (b) Offshore circulation time series for the January 2012 window. (c) The FFT power amplitude is plotted as a function of period. The sharp peak near a $\sim$12.4\,h period identifies the semidiurnal (M$_2$) tide as the dominant oscillatory forcing controlling along-sound transport.}
  \label{fig:tide}
\end{figure}

LIS was used as the study domain, extending from the East River in the west to The Race in the east, with the analysis focused on the main Sound rather than the adjacent open Atlantic shelf. Six locations along the Connecticut shoreline were selected as release sites: Bridgeport, Stratford, New Haven, Old Saybrook, Niantic, and New London as shown in Fig.~\ref{fig:tide} (a). Bridgeport, Stratford, and New Haven represent central-LIS sources, while Old Saybrook, Niantic, and New London represent eastern-LIS sources, enabling source-dependent transport to be compared across the two regions within the same hydrodynamic domain.

Hourly surface-current fields were obtained from the Northeast Coastal Ocean Forecast System (NECOFS), implemented using the Finite Volume Community Ocean Model (FVCOM) \cite{NECOFS_FVCOM_LIS}. The data were accessed through the THREDDS/OPeNDAP server maintained by the School for Marine Science and Technology (SMAST) at the University of Massachusetts Dartmouth. The primary 2012 analysis used monthly files from the NECOFS GOM3 hindcast archive (\texttt{Seaplan\_33\_Hindcast\_v1}), whereas the matched 2025–2026 windows used hourly fields from the NECOFS FVCOM Ocean Northeast forecast dataset. NECOFS is a regional ocean forecast system based on the unstructured-grid FVCOM, which simulates three-dimensional circulation in the northeastern US coastal ocean. The model is forced by atmospheric winds and heat fluxes, tidal and open-boundary ocean conditions, and freshwater inputs from coastal rivers, producing hourly fields of water level, velocity, temperature, and salinity. Model-grid coordinates and eastward and northward surface velocities were extracted from the NetCDF files, standardized to a common coordinate convention, and used for all flow and particle-transport calculations.

The primary analysis covered the full year of 2012. In the main text, we present representative windows from January, April, July, and October to characterize winter, spring, summer, and fall conditions, respectively; results for the remaining months are provided in the Supplementary Materials. Matched windows from October 2025, January 2026, April 2026, and July 2026 were analyzed using the same procedures as a robustness comparison. For the matched-year analysis, FVCOM fields were sampled onto a common grid before surface-speed and kinetic-energy statistics were compared. Meteostat-based meteorological data were used only to provide additional environmental context \cite{meteostat_weather}.

\subsection{Transport and dispersion analyses}

To determine the dominant flow time scale, relative vorticity was integrated over an offshore LIS mask containing water points more than $5\,\mathrm{km}$ from the shoreline. The resulting circulation time series was analyzed using a Fast Fourier Transform. Backward finite-time Lyapunov exponent (FTLE) fields were then calculated over a $25\,\mathrm{h}$ integration period to identify finite-time attracting transport structures. Detailed flow and mixing methods are provided in Supplementary Materials, Section S1.1.

For the quasi-passive transport simulations, 300 particles were released from each source and tracked for roughly a month using the time-dependent FVCOM surface velocities. Unresolved horizontal diffusion was represented using a random-walk model with diffusivity, which is assumed to be $D=5.0\,\mathrm{m^2\,s^{-1}}$, and a reflective boundary condition was applied at the shoreline. Detailed particle-tracking methods are provided in Supplementary Materials, Section S1.2.

Particle displacements were resolved into along-sound and cross-sound components. Directional spreading was quantified using the corresponding mean-square displacements and their ratio. A $1\sigma$ covariance ellipse was also fitted to each particle cloud, with ellipse area, orientation, and principal-axis lengths used to characterize two-dimensional dispersion. For the inverse analysis, trajectories were examined through 300 hr after release to identify qualifying nearshore events. An event was recorded when a particle remained continuously within 3 km of the coastline and within the same detection region for 12 hr. Additional non-overlapping events were recorded for longer residence intervals. The coastline band was divided into three longitudinal sectors (i.e., western LIS, central LIS, and eastern LIS) and each sector was separated into north/upper- and south/lower-shore regions according to the nearest classified coastline, producing six nearshore detection regions. The isolated Stratford Shoal/Middle Ground feature in central LIS was excluded from the coastline-distance reference and detection mask. Forward source-to-region event counts were converted to source-specific event rates, combined with equal source priors, and row-normalized to obtain the posterior source probability for each nearshore detection region. Detailed dispersion and inverse-attribution methods are provided in Supplementary Materials, Section S1.3.

A reduced two-dimensional model was applied as a sensitivity analysis to consider the effects of particle inertia by varying the density parameter $R$ and response time $\tau_p$. The dimensionless Stokes number $St$ was defined relative to the semidiurnal tidal period ($T_{\mathrm{M_2}}$), $St={\tau_p}/{T_{\mathrm{M_2}}}$. This analysis was used to evaluate departures from the quasi-passive transport framework rather than to represent individual polymer types or particle geometries. Detailed methods for incorporating particle inertia into the dispersion simulations are provided in Supplementary Materials, Section S1.4.

\section{Results and Discussion}

\subsection{Seasonal environmental forcing and circulation}

\begin{figure}[htbp]
  \centering
  \includegraphics[width=0.95\textwidth]{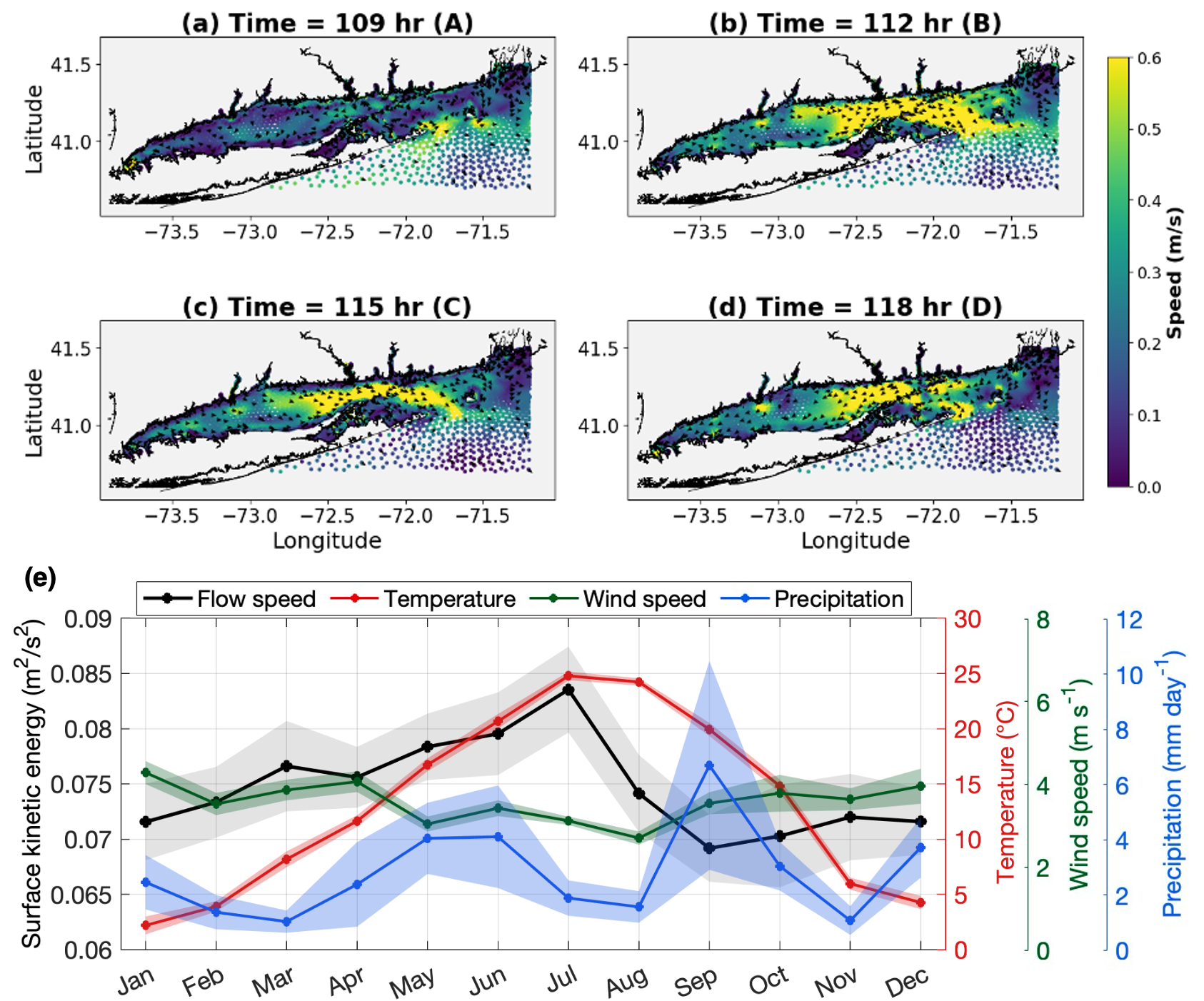}
  \caption{\textit{Tidal and seasonal flow of LIS surface circulation in 2012.} (a)-(d) Surface velocity fields during four representative phases of the January 2012 semidiurnal tidal cycle ($t=$ (a) 109, (b) 112, (c) 115, (d)118\,hr). These phases correspond to points A-D in the zoomed-in plot shown in Fig. 1 (b). Arrows indicate flow direction and color indicates current speed. Flow reverses along the main axis of LIS, while currents remain intensified near The Race. (e) Monthly LIS-wide mean surface kinetic energy, air temperature, wind speed and precipitation during 2012. The shaded bands indicate the standard error of the monthly mean, calculated across daily values. Kinetic energy increases from winter into summer and reaches its maximum in July, while the meteorological variables are shown as environmental context rather than as direct causal diagnostics. }
  \label{fig:VelocityForce}
\end{figure}

LIS surface circulation is dominated by semidiurnal tidal reversal along the east--west axis of the Sound. The January 2012 velocity fields show that flow direction reverses across the four selected tidal phases, while current speed remains consistently elevated near the eastern entrance, particularly around The Race (Fig.~\ref{fig:VelocityForce} (a)-(d)). Similar phase-dependent flow reversals were observed in the other monthly windows, as shown in Fig.~S1. In contrast, the central Sound near New Haven and Bridgeport exhibits weaker and more broadly distributed surface flow. This spatial contrast provides the hydrodynamic basis for the different transport regimes examined below.

Calculated from the surface flow velocity through the year, LIS-wide mean surface kinetic energy also varies on seasonal time scales, increasing from winter into spring and summer, reaching its highest value in July, and decreasing again in fall (Fig.~\ref{fig:VelocityForce} (e)). This increase broadly coincides with the seasonal rise in air temperature, whereas precipitation varies less regularly and is included only as environmental context for runoff and freshwater influence within the LIS watershed. Seasonal thermal gradients in the water column contribute to changes in stratification and surface circulation. Together, these diagnostics show that short-term particle transport occurs within a semidiurnally reversing flow field whose overall intensity varies among the analyzed monthly windows.

\subsection{FTLE mixing structure is topographically fixed}

\begin{figure}[h]
  \centering
  \includegraphics[width=1.0\textwidth]{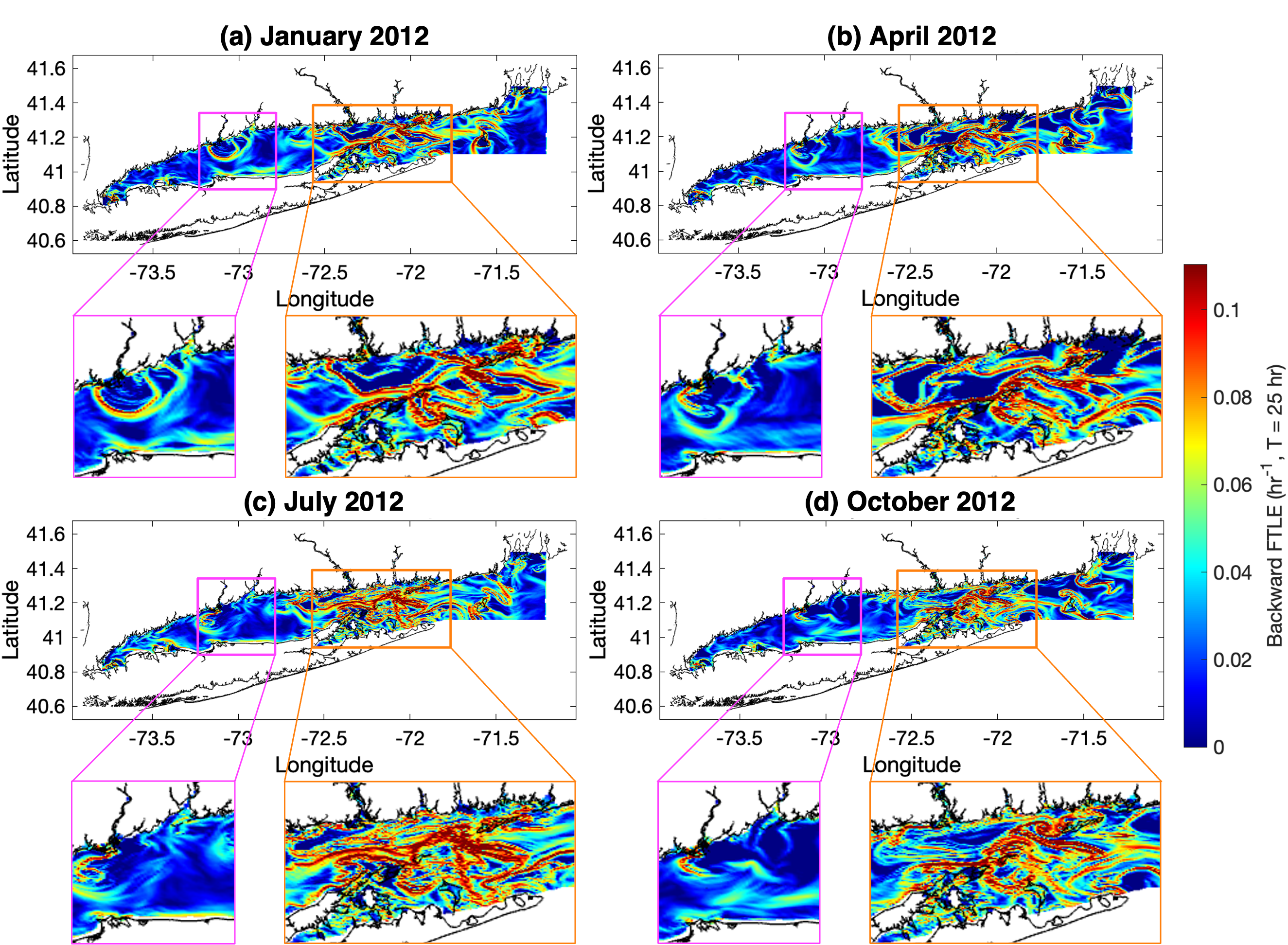}
  \caption{\textit{Seasonal backward FTLE ridges.} FTLE ridges are detected at the first circulation peak after 25 hr in (a) January, (b) April, (c) July, (d) October 2012. Zoomed-in views of the FTLE ridges in eastern and central LIS are highlighted by magenta and orange boxes, respectively. The dense ridge skeleton near The Race recurs in all seasons, confirming a topographically controlled mixing geometry. FTLE fields at 3, 6, and 9 hr after the corresponding circulation peak are shown for these months in Fig.~S1 of the Supplementary Materials. Results for all months of 2012 are shown in Fig.~S2 of the Supplementary Materials. }
  \label{fig:ftle}
\end{figure}

Backward finite-time Lyapunov exponent (FTLE) fields were used to identify attracting Lagrangian coherent structures, which represent regions where nearby surface trajectories converge over the integration window. In this analysis, backward FTLE was computed over a 25-hour window, approximately two semidiurnal tidal cycles, so the resulting ridges describe short-time attracting transport structures rather than instantaneous velocity features. As shown in Fig.~\ref{fig:ftle}, a dense FTLE ridge skeleton is repeatedly concentrated near The Race in winter, spring, summer, and fall. The strong velocity shear generated as tidal currents interact with the islands, channels, and constricted topography of the eastern Sound contributes to the formation of these high-FTLE ridges. The Supplementary Materials Fig.~S1 and Fig.~S2 show similarly consistent FTLE patterns across the different time points in a day and different month in a year.

Although ridge intensity and fine-scale structure vary across seasons, the strongest and most persistent FTLE features remain concentrated near the eastern constriction. This persistence suggests that the dominant mixing geometry is governed primarily by the fixed topography of LIS, particularly the narrow passages and island chain surrounding The Race (see the zoom-in view boxed in orange). Tidal flow through this complex geometry generates strong shear and repeatedly organizes attracting transport structures. In contrast, central LIS lacks comparable island-induced geometric constraints, and the spatial heterogeneity of FTLE there may instead reflect variations in bathymetry, salinity gradients, stratification, and local circulation (see Fig.~S3 of the Supplementary Materials). Seasonal forcing can modify the strength and detailed shape of the FTLE field, but it does not displace the main ridge network from this topographically constrained eastern-gateway region.

This persistent FTLE pattern establishes a stationary mixing backbone for the particle-dispersion behavior discussed below. Particles released from New Haven or Bridgeport may experience different spreading rates from those released near Niantic or New London, but their redistribution still occurs within a transport geometry organized by the eastern entrance. The Race therefore functions as a persistent LIS mixing gateway: seasonal circulation changes modulate the strength and fine-scale structure of the FTLE ridge network, while island-induced shear and the constricted topography maintain the location of the dominant attracting structures. Correlation analysis further shows that hourly FTLE variability is most closely associated with flow speed and, among the examined meteorological variables, is more strongly related to wind than to temperature or precipitation (Fig.~S4-6, Supplementary Materials).

\subsection{Source location controls the dispersal regime}

\begin{figure}[htbp]
  \centering
  \includegraphics[width=0.95\textwidth]{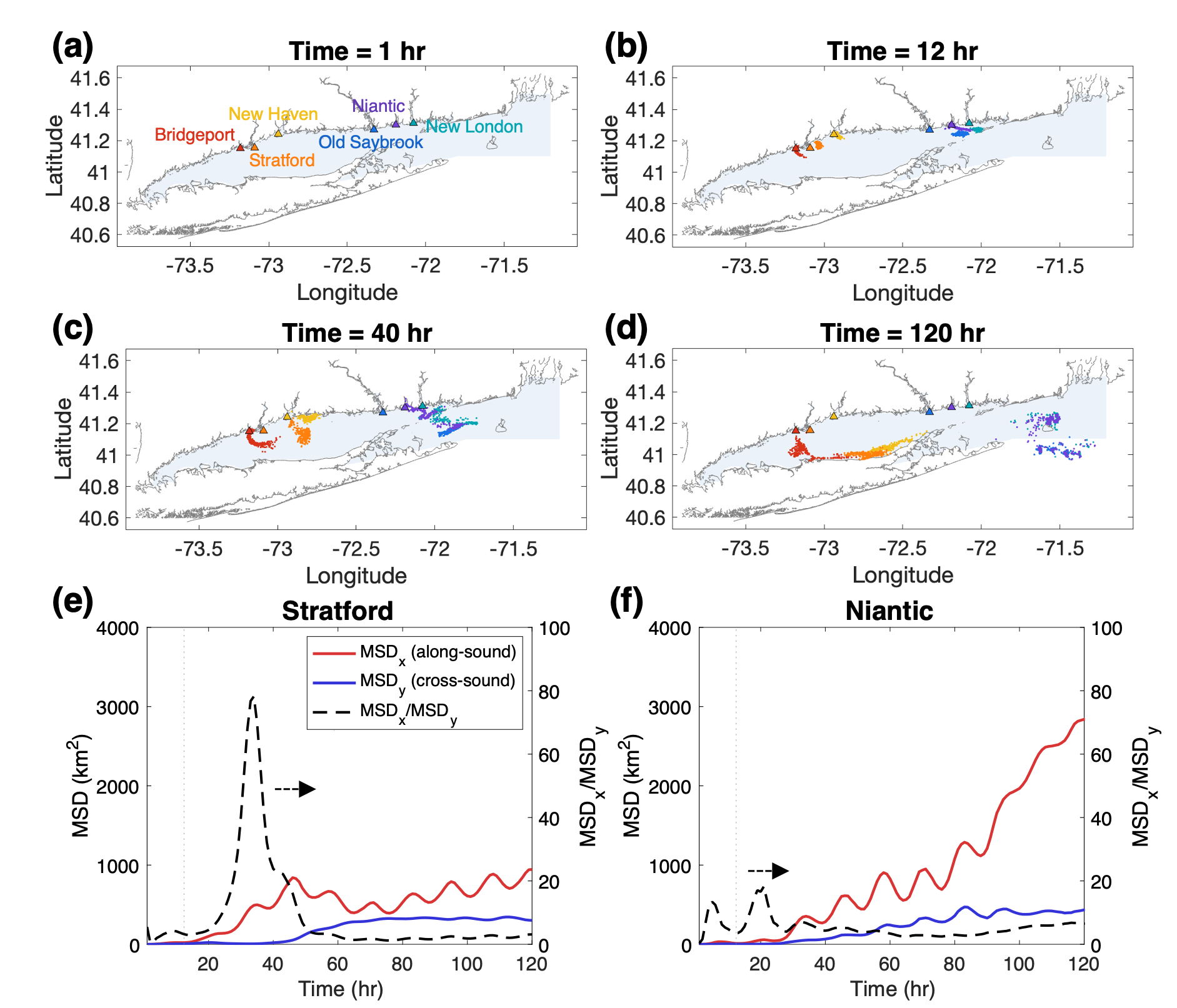}
  \caption{\textit{Particle distribution in LIS through 120~hr in January 2012.} (a-d) Particle distribution clouds in LIS at time = (a) 1 hr, (b) 12 hr, (c) 40 hr, and (d) 120 hr after releasing at a circulation peak. (e,f) Time evolution of the along-sound MSD ($\mathrm{MSD}_x$, red solid line) and cross-sound MSD ($\mathrm{MSD}_y$, blue solid line) for (e) Stratford and (f) Niantic. The black dashed line shows the ratio $\mathrm{MSD}_x/\mathrm{MSD}_y$, referenced to the right-hand vertical axis. Results for the other four release sites are shown in Fig.~S7 of the Supplementary Materials.}
  \label{fig:Source}
\end{figure}

Release location produced the clearest separation in dispersal behavior. Particles released from central LIS sources such as Stratford remained organized by the dominant along-sound tidal motion: after 120~h, their particle clouds were narrow, elongated, and aligned with the main axis of the Sound, as shown in Fig.~\ref{fig:Source} (a-d). This geometry is consistent with strongly anisotropic transport, with the along-sound MSD reaching approximately 80--100 times the cross-sound MSD at some times during the 120-hr transport period in representative cases (see Fig.~\ref{fig:Source} (e) and Fig.~S7 (a, b) in the Supplementary Materials). The corresponding dispersion ellipses grew comparatively slowly, indicating that particles introduced from the central LIS sources on the Connecticut shoreline tend to remain in a retentive tidal-sloshing regime rather than spreading rapidly toward The Race.

Eastern sources behaved differently. Releases from locations closer to The Race enter a region where stronger tidal velocities, shoreline curvature, and bathymetric constriction generate enhanced shear and mixing. Their particle clouds are broader and more nearly circular than those produced by central LIS sources. Throughout the 120-hr transport period, their along-sound to cross-sound MSD ratios remain below 20 (see Fig.~\ref{fig:Source} (f) and Fig.~S7 (c, d) in the Supplementary Materials). We also tracked the FTLE sampled along particle trajectories over the 120-hr transport period; the three eastern sources consistently exhibited higher mean trajectory-averaged FTLE values than the three central sources (Fig.~S8 in the Supplementary Materials). This further supports the interpretation that particles released near the eastern entrance experience stronger finite-time stretching and mixing.

The endpoint ellipse-area statistics reinforce this geographic contrast. As shown in Fig.~\ref{fig:month2city}, Niantic consistently produces substantially larger mean 120-hr dispersion-ellipse areas than Stratford across the four representative 2012 windows, despite both sources being analyzed using the same release phases, tracking duration, diffusivity, and shoreline treatment. This contrast is not limited to these two representative locations. Figs.~S9--S14 of the Supplementary Materials show that, across all months of 2012, the three eastern LIS sources consistently produce larger mean 120-hr dispersion-ellipse areas than the three central LIS sources. This persistent regional separation suggests that source location determines how rapidly released particles encounter distinct transport structures within LIS. Particles released in central LIS are more likely to undergo repeated tidal sloshing and local retention along the central Connecticut shoreline, whereas those released in eastern LIS more rapidly interact with the topographically fixed mixing corridor near The Race, promoting broader dispersion.

\subsection{Seasonal forcing modulates spread and shape}
Seasonal forcing in LIS modified the magnitude and geometry of particle dispersion without eliminating the broader geographic contrast between central- and eastern-LIS sources. Across January, April, July, and October, representing winter, spring, summer, and fall, respectively, central-LIS sources such as Stratford generally remained relatively compact, whereas eastern-LIS sources such as Niantic exhibited broader dispersion. Within this persistent spatial organization, however, particle-cloud area and aspect ratio varied among the four seasonal windows. As shown in Fig.~\ref{fig:phase} and Fig.~S15-S17, Stratford remains more compact than Niantic in every seasonal window, while both sources exhibit month-to-month variations in dispersion, reflecting this second-order seasonal modulation.

\begin{figure}[htbp]
  \centering
  \includegraphics[width=1\textwidth]{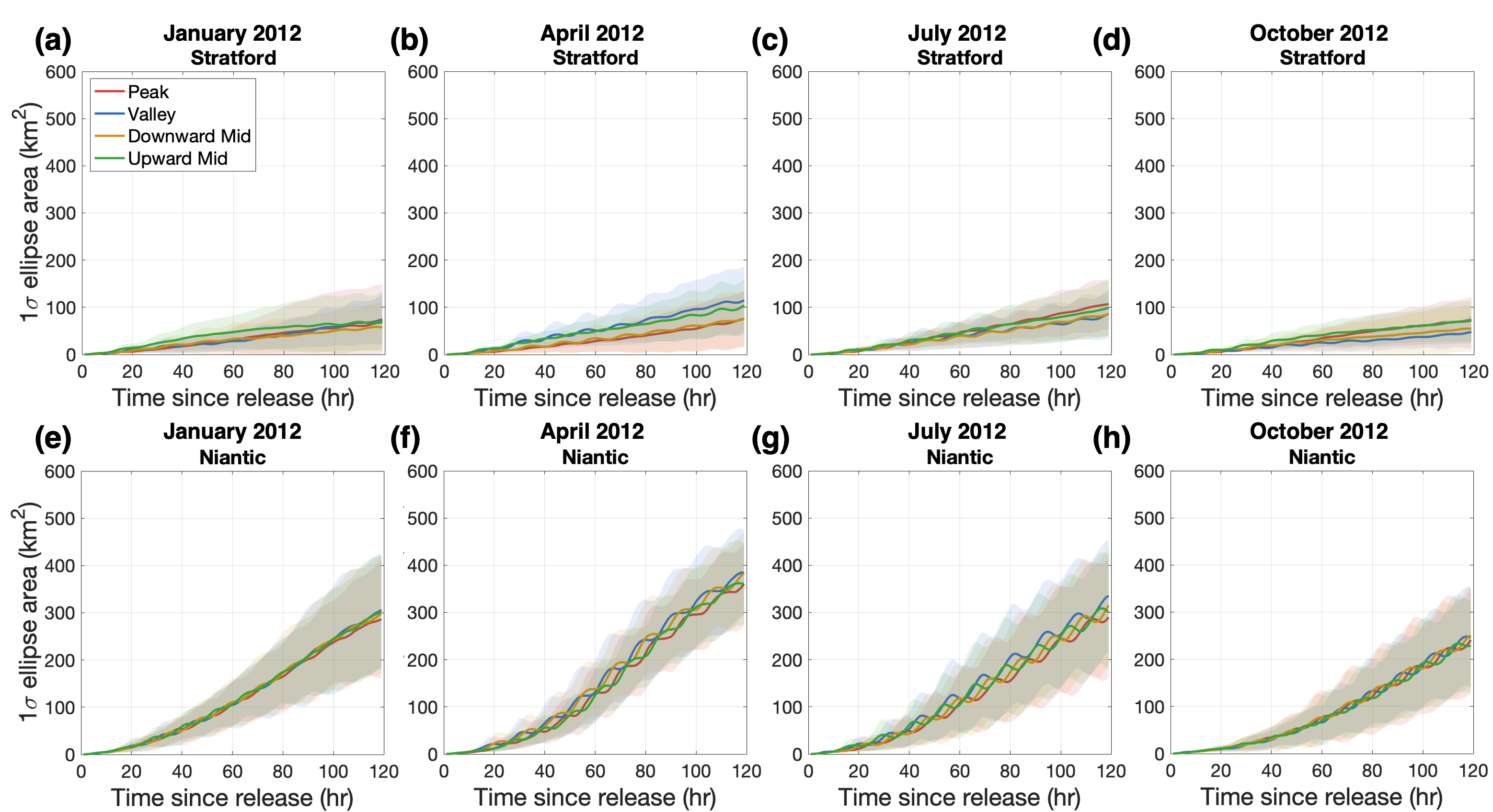}
  \caption{\textit{Monthly evolution of dispersion-ellipse area in 2012.} Time evolution of dispersion-ellipse area for (a-d) Stratford and (e-h) Niantic during (a, e) January, (b, f) April, (c, g) July, and (d, h) October 2012. Colored curves and shading show the four tidal-phase ensemble means and their release-to-release variability. The seasonal spread in ellipse area shows that particles can disperse more during spring or summer times. Results for all six cities and all months of 2012 are shown in Figs.~S9--S14 of the Supplementary Materials. }
  \label{fig:month2city}
\end{figure}

Across the four representative months of 2012, Niantic reached its largest mean endpoint area in April, whereas Stratford showed similarly high mean endpoint areas in April and July (Fig.~\ref{fig:month2city}). October produced the smallest mean baseline area for both sources. Because the present diagnostics summarize surface velocity, meteorological context, and particle geometry rather than direct discharge or stratification budgets, these patterns are interpreted as month-specific LIS flow-state effects rather than isolated attribution to one seasonal mechanism.

These seasonal differences matter for interpretation because the same LIS release site can imply different short-term exposure footprints depending on the month. Particles released from Stratford remain relatively retentive across seasons, although spring conditions can broaden their cross-Sound footprint. In contrast, particles released from Niantic consistently exhibit greater dispersion, while their absolute dispersion area varies substantially among the representative months of 2012, as shown in Fig.~\ref{fig:month2city}. Seasonal forcing therefore modulates, rather than overrides, the persistent geographic contrast between central- and eastern-LIS transport regimes.

\subsection{Tidal phase at release provides finer modulation}

\begin{figure}[htbp]
  \centering
  \includegraphics[width=1.0\textwidth]{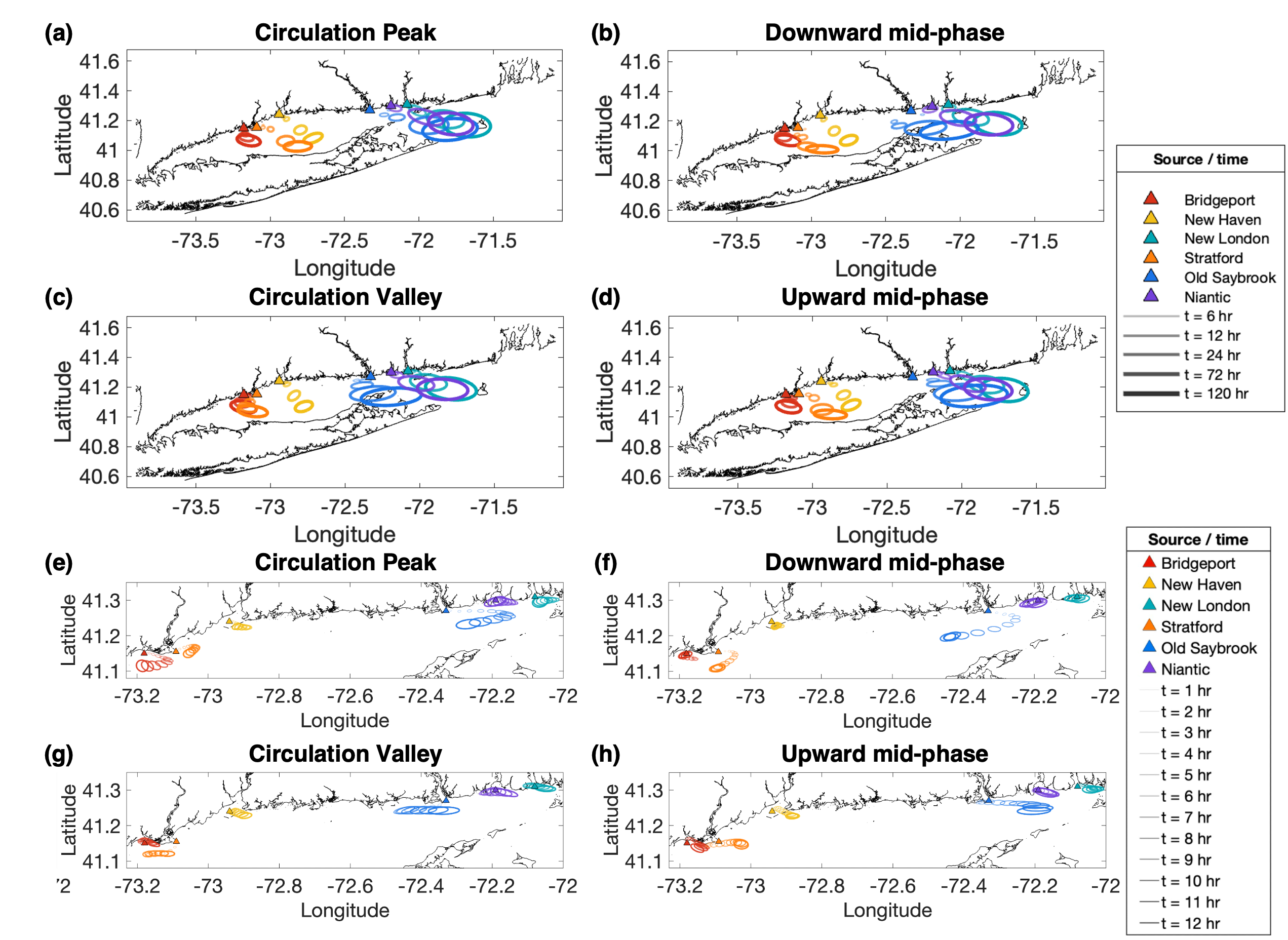}
  \caption{\textit{Release-phase dependence of dispersion ellipses in LIS through 120 hr in January 2012.} Particle distributions at (a,e) circulation peak, (b,f) downward mid-phase, (c,g) circulation valley, and (d,h) upward mid-phase are compared for the central-LIS sources (Bridgeport, Stratford, and New Haven) and the eastern-LIS sources (Old Saybrook, Niantic, and New London). (a–d) show the dispersion ellipses over longer time scales at $t$ = 6, 12, 24, 72, and 120 hr, whereas (e–h) provide zoomed-in views near the release locations, showing the dispersion ellipses during the first 12 hr after release. Release timing within the LIS tidal cycle changes ellipse size and orientation but preserves the central-Sound versus eastern-entrance contrast. Corresponding results for spring (April), summer (July), and fall (October) 2012 are shown in Fig.~S15--S17 of the Supplementary Materials.}
  \label{fig:phase}
\end{figure}

To test whether particle spreading depends on the tidal phase at release, four phase-anchored release ensembles were compared: circulation peak, downward mid-phase, circulation valley, and upward mid-phase. Circulation peaks and valleys were identified as local maxima and minima of the smoothed offshore circulation time series, as illustrated by the labeled tidal-cycle points in Fig.~\ref{fig:tide} (b). Downward and upward mid-phases were defined as the times when circulation crossed the midpoint between adjacent peak-valley and valley-peak pairs, respectively; the dominant semidiurnal tidal forcing is confirmed by the M2 peak in the FFT spectrum shown in Fig.~\ref{fig:tide} (c). Each ensemble tracks particles from Bridgeport, Stratford, New Haven, Old Saybrook, Niantic, and New London for 120 hr, so the comparison isolates release timing while keeping the central-versus-eastern LIS source configuration and tracking duration fixed. As shown in Fig.~\ref{fig:phase}, the resulting dispersion ellipses are broadly similar across the four tidal phases, but their sizes, centers, and orientations show repeatable phase-dependent differences.

The phase dependence is most visible as small shifts in ellipse orientation and downstream displacement rather than as a complete reorganization of the transport pattern, as shown by the panel-to-panel differences in Fig.~\ref{fig:phase}. For example, releases at peak and valley phases produce particle clouds that occupy similar source-dependent regions, while the downward-mid and upward-mid releases slightly rotate or displace the ellipses relative to those extrema. These differences are more pronounced during the early stage of dispersion (Fig.~\ref{fig:phase}(e)-(h)) and become less significant at longer times. Similar phase-dependent variations are observed in the other seasons, as shown in Figs.~S15--S17 of the Supplementary Materials. This behavior indicates that the tidal phase determines the initial direction and strength of advection during the first part of the trajectory, which then influences the final 120-hr particle cloud geometry.

However, these differences remain secondary compared with the larger LIS spatial controls identified above. Across all four release phases, the ellipses from the three central-LIS sources remain separated from those of the three eastern-LIS sources, and the strongest eastward spreading remains associated with the source locations closest to The Race, as shown in Fig.~\ref{fig:phase}. Thus, tidal phase acts as a fine-scale timing control that modulates ellipse size and orientation, but it does not override the first-order contrast between central-LIS retention and eastern-LIS mixing.

\subsection{Particle inertia enhances dispersion}

The numerical simulations show that LIS particle dispersion depends jointly on the density parameter $R$ and particle response time $\tau_p$, or equivalently on $R$ and the dimensionless Stokes number $St=\tau_p/T_{M_2}$. To provide physical context for these parameters, hypothetical scale estimates were calculated for objects with different sizes and density ratios. Following the model definition, $R=2\rho_f/(\rho_f+2\rho_p)=2/(1+2\rho_p/\rho_f)$, where $\rho_p$ and $\rho_f$ are the densities of the particle and fluid, respectively. The particle response time was estimated as $\tau_p=\rho_p d_p^2/(18\mu)$, where $d_p$ is the characteristic particle diameter and $\mu$ is the dynamic viscosity of the fluid. For nonspherical objects, a volume-equivalent diameter $d_{\rm ve}$ was used as $d_p$. The Stokes number in this study was defined as $St=\tau_p/(12.4~\mathrm{h})$, using the M$_2$ tidal period as the characteristic timescale (see Fig.~\ref{fig:tide}(c)). For an assumed 500-mL hollow plastic bottle with a height $h$ of 20~cm and a body diameter $d$ of 6~cm, and an effective bulk-density ratio of $\rho_p/\rho_f\approx0.02$, the calculation gives $R\approx1.92$. The volume equivalent diameter of the bottle is defined as $d_{\rm{ve}}=(3d^2h/2)^{1/3}$. This gives $d_{\rm{ve}}\approx10.3$ cm and it is used to calculate $\tau_p\approx3.01\times10^{-3}$~h, and $St\approx2.42\times10^{-4}$. For an assumed 1-mm plastic microfibre with $\rho_p/\rho_f\approx1.4$, it gives $R\approx0.526$, $\tau_p\approx1.42\times10^{-7}$~h, and $St\approx1.15\times10^{-8}$. As biological-scale contrast cases, an oyster larva with $d_{\rm ve}=0.078$ mm and $\rho_p/\rho_f\approx1.05$ gives a similarly small response time ($R\approx0.645$, $\tau_p\approx9.05\times10^{-8}$~h, $St\approx7.29\times10^{-9}$), whereas a fish with $d_{\rm ve}=142.28$ mm and the same density ratio gives a substantially larger response time ($R\approx0.645$, $\tau_p\approx0.30$~h, $St\approx0.024$). In the fish example, locomotion is neglected and the fish is treated as a passive drifting body. The modeled particle assumptions also omit nonspherical drag, orientation, deformation, biofouling, active swimming, and feedback on the carrier flow. Representative values of $St$ and $R$ for additional objects are summarized in Table S1 of the Supplementary Materials.

\begin{figure}[htbp]
  \centering
  \includegraphics[width=1\textwidth]{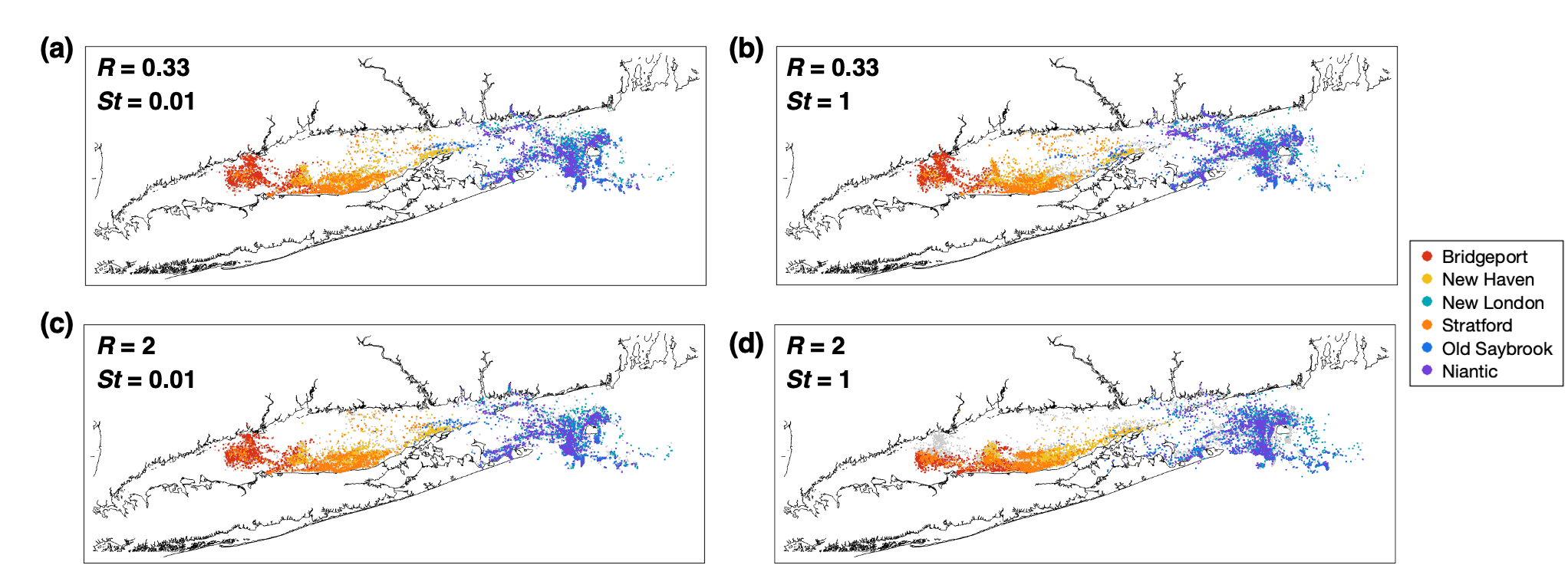}
  \caption{\textit{Particle distribution clouds after 120 hr in January 2012 for representative combinations of density parameter $R$ and the Stokes number $St$.} (a) $R = 0.33$, $St = 0.01$; (b) $R = 2$, $St = 0.01$; (c) $R = 0.33$, $St = 1$; and (d) $R = 2$, $St = 1$. Gray dots show the passive-tracer baseline used in the preceding simulations, corresponding to $R=2/3$ and $St=0$. Particle inertia modifies cloud extent while preserving the geographic contrast between compact central-LIS releases such as Stratford and broader eastern-LIS releases such as Niantic. Particle distribution clouds in an earlier stage (e.g., 12 hr and 40 hr) are shown in Fig. ~S18 of the Supplementary Materials.}
  \label{fig:inertiadot}
\end{figure}

These scale estimates connect the modeled parameter space to objects of different characteristic sizes and densities, while the passive limits of the reduced model provide a useful framework for interpreting the resulting transport trends. At $R=2/3$ , the particle is neutrally buoyant and the inertial forcing term vanishes. Likewise, particles approach passive-tracer behavior as $\tau_p$ and $St$ become very small because their slip velocity relaxes rapidly. Appreciable inertial effects therefore require both a finite response time and a density parameter sufficiently different from $2/3$. Within the reduced-model scaling, $\tau_p\propto d_p^2$, so for particles with a comparable density ratio $R$, a larger characteristic size corresponds to a larger $St$ and a slower adjustment to the surrounding flow, allowing greater departures from passive-tracer trajectories. This does not imply, however, that larger particles necessarily disperse farther. The resulting transport also depends on the density parameter and on the flow structures encountered along the trajectory. Therefore, increasing particle size increases the potential for departure from passive transport rather than guaranteeing a larger dispersion footprint.

\begin{figure}[htbp]
  \centering
  \includegraphics[width=0.95\textwidth]{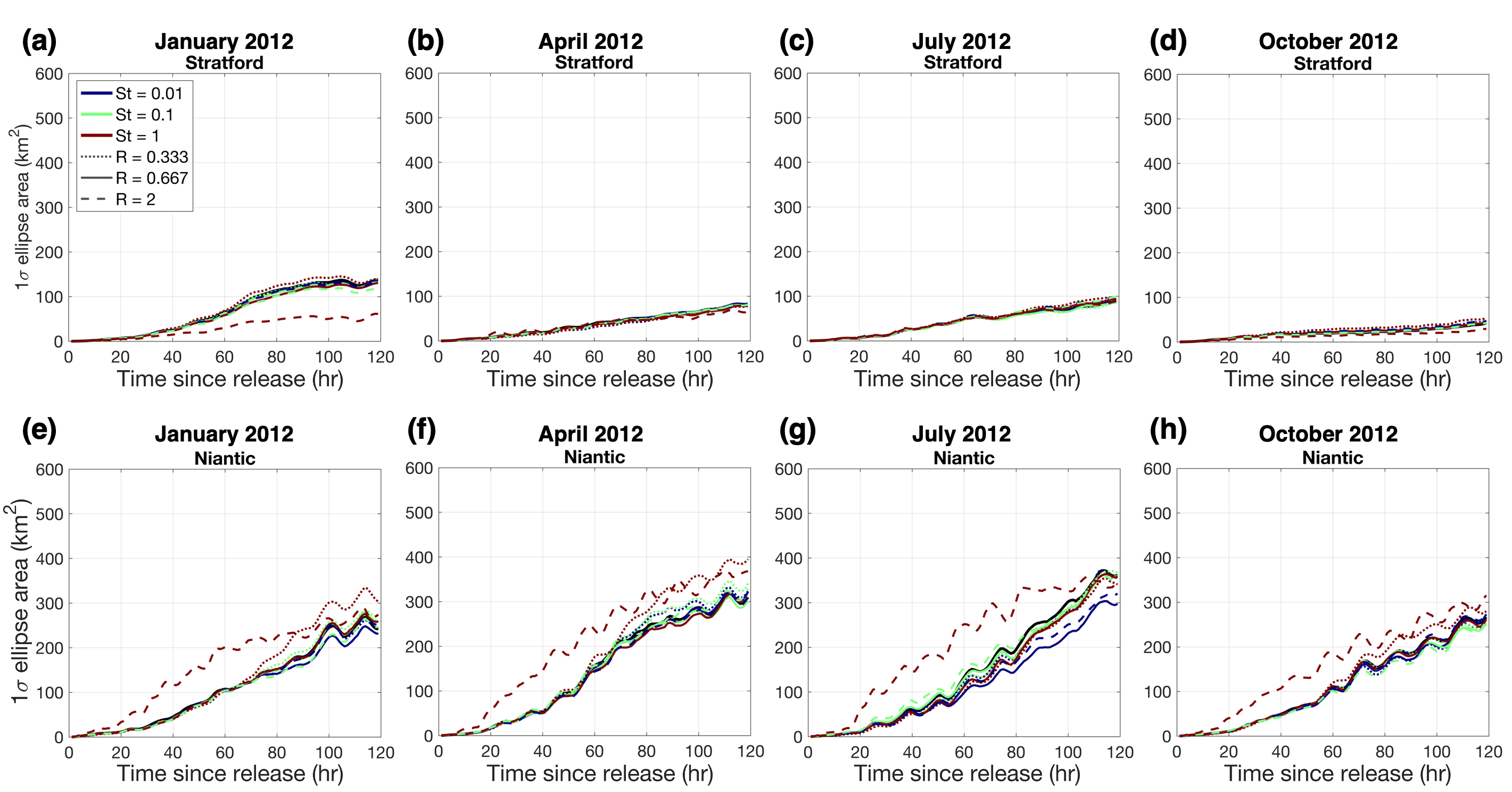}
  \caption{\textit{Dispersion-ellipse area across source locations, seasons, and particle inertia.} Time evolution of dispersion-ellipse area for (a-d) Stratford and (e-h) Niantic during (a, e) January, (b, f) April, (c, g) July, and (d, h) October 2012. Color denotes $St$, with values of $0.01$, $0.1$, and $1$ and line style denotes $R$, with values of $1/3$, $2/3$ and $2$. }
  \label{fig:inertia}
\end{figure}

As shown in Figs.~\ref{fig:inertiadot} and \ref{fig:inertia}, increasing $\tau_p$ and $St$ produces larger departures from passive trajectories for both heavy ($R=0.33$) and buoyant ($R=2$) particles, with the strongest area enhancement occurring for buoyant particles from the eastern-LIS source. Particles released from the central-LIS source remain comparatively compact within the central-LIS sloshing regime, whereas those released from the eastern-LIS source occupy much larger areas as they interact with the strong shear and mixing zone near The Race. These inertial effects become increasingly pronounced over the course of particle transport (Fig.~S18 of the Supplementary Materials). Thus, departures from passive-tracer behavior enhance the existing source-dependent contrast in LIS transport and dispersion without changing the underlying geographic pattern.

\subsection{Reproducibility in contemporary (2025--2026) windows}
\begin{figure}[htbp]
  \centering
  \includegraphics[width=1.0\textwidth]{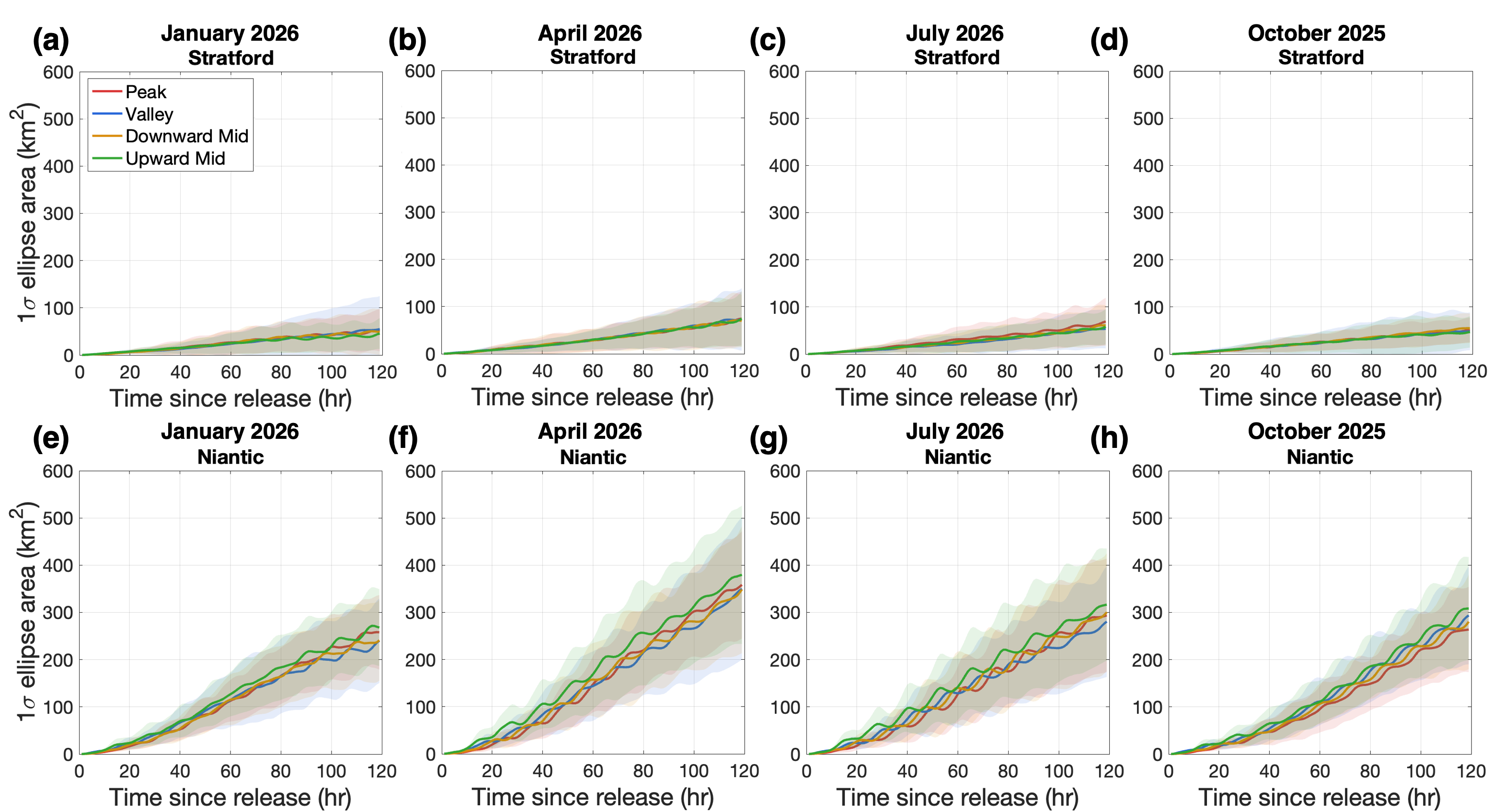}
  \caption{\textit{Matched contemporary dispersion windows.} Time evolution of dispersion-ellipse area for particles released from (a-d) the central LIS source at Stratford and (e-h) the eastern LIS source at Niantic during (a, e) January 2026, (b, f) April 2026, (c, g) July 2026, and (d, h) October 2025. Colored curves and shading show the four tidal-phase ensemble means and their release-to-release variability. Monthly spatially averaged surface kinetic energy, air temperature, wind speed, and precipitation across LIS from October 2025 to July 2026 are shown in Fig. ~S19 of the Supplementary Materials.}
  \label{fig:recent}
\end{figure}

\begin{figure}[htbp]
  \centering
  \includegraphics[width=1.0\textwidth]{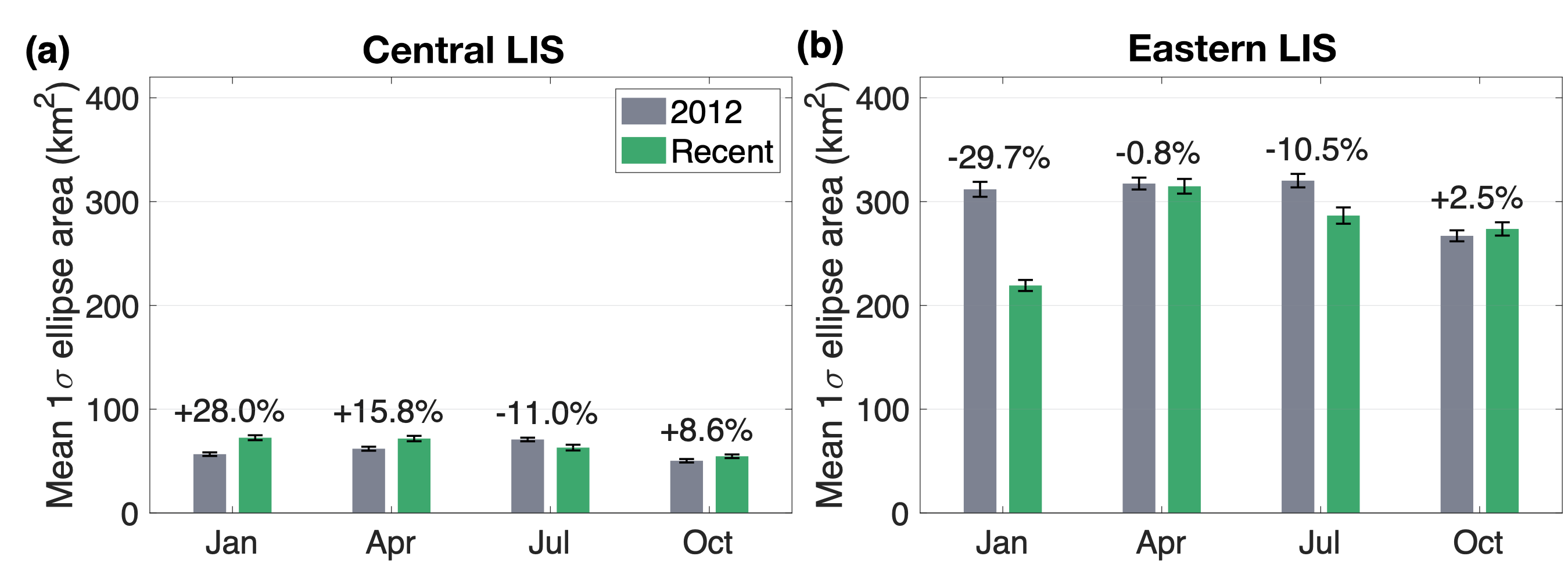}
  \caption{\textit{Endpoint dispersion-area comparison between 2012 and recent years in LIS.} Bars show the mean 120-hr $1\sigma$ dispersion-ellipse area pooled across the four phase-anchored release ensembles for particles released from (a) the central LIS source and (b) the eastern LIS source. Gray bars show the 2012 results for January, April, July, and October, while green bars show the corresponding matched results from January, April, and July 2026 and October 2025. Labels report the contemporary percent change relative to the corresponding 2012 month, and error bars show the Standard Error of the Mean (SEM) where release-level values are available. }
  \label{fig:recent-summary}
\end{figure}

After testing sensitivity to particle dynamics, the matched contemporary simulations were used to test whether the contrast between central- and eastern-LIS transport regimes observed in 2012 persists under more recent hydrodynamic conditions. As shown in Fig.~\ref{fig:recent}, the geographic contrast indicated by the endpoint ellipse-area statistics is further confirmed by comparing results from October 2025, January 2026, April 2026, and July 2026 with the corresponding months in 2012 using the same release sites, tidal-phase categories, 120-hr tracking horizon, and ellipse-area metric. We further compare the central- and eastern-LIS mean value of the endpoint ellipse area (see Fig.~\ref{fig:recent-summary}). However, the magnitude and even the direction of the matched-month changes varied among particle release sources.

This specific source-to-source variability likely reflects the strong influence of local hydrodynamic conditions on particle dispersion, including current gradients, tidal channels, shoreline constraints, and estuarine retention, rather than changes in the LIS-wide mean flow speed alone. Although the average flow speed differed only modestly between the two periods (see Fig.~S4 and Fig.~S19 of the Supplementary Materials), the resulting changes in dispersion area varied considerably between release sites. For example, as shown in Fig.~S20 of the Supplementary Materials, Bridgeport generally showed increased dispersion, whereas nearby Stratford showed persistent decreases, suggesting that small changes in local circulation can produce contrasting transport responses. In eastern LIS, strong tidal exchange near the Race and circulation associated with the Connecticut and Thames River mouths (see Fig.~\ref{fig:tide} for the locations of both rivers) may further affect particle transport. Interannual differences in wind forcing, freshwater input, stratification, tidal amplitude, and subtidal circulation may also contribute to the observed seasonal patterns. In addition, the final ellipse area is derived from the covariance of particle positions and does not represent the actual water area occupied by the particles. When the particle distribution becomes elongated, curved, or multimodal, the ellipse area may change substantially even if the actual mixed area changes much less. Therefore, these results should be interpreted as source- and season-specific differences between the two modeled periods rather than as a uniform long-term change across LIS.

\subsection{Inverse source attribution from nearshore coastline detections}

\begin{figure}[htbp]
  \centering
  \includegraphics[width=1\textwidth]{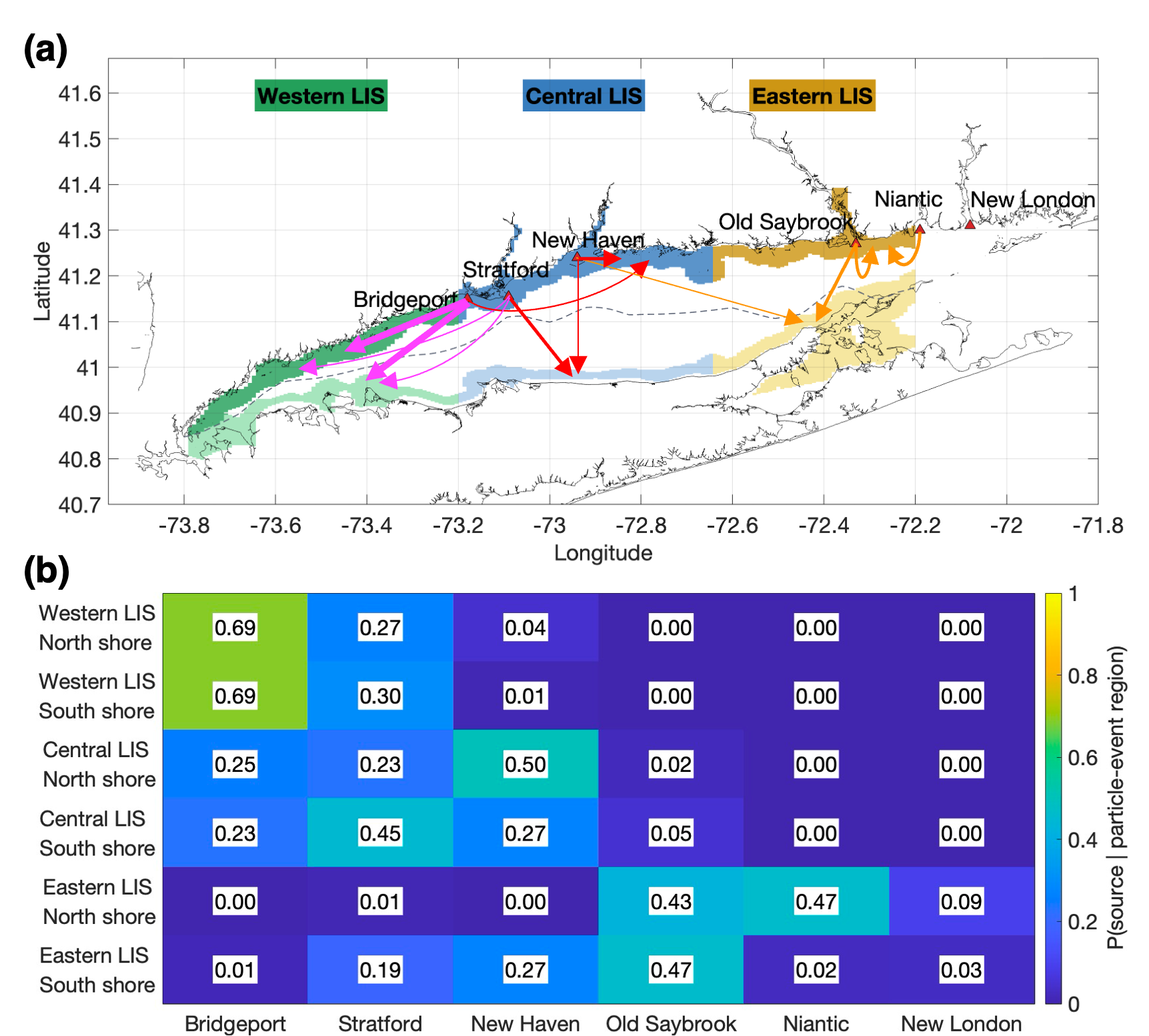}
  \caption{\textit{LIS nearshore detection regions and inverse source attribution for the 2012 particle-event ensembles.} (a) Modeled water within $3\,\mathrm{km}$ of the coastline is divided into western, central, and eastern with each sector further separated into north/upper- and south/lower-shore regions. Darker and lighter shades denote the two shores, respectively; uncolored water lies outside the nearshore detection band, and red triangles mark the six release sources. Arrows indicate inferred source-to-detection pathways based on the posterior probabilities in (b), with arrow thickness grouped by probability: thick for $P\geq 0.6$, intermediate for $0.4\leq P<0.6$, and thin for $0.25\leq P<0.4$. Magenta, red, and orange arrows denote pathways associated with detections in western, central, and eastern LIS, respectively. (b)
  Row-normalized event-conditioned posterior probability $P(s\mid d,\mathcal{E})$, obtained from the forward 300-hr source-specific qualifying-event rates under equal source priors. Both western coastline sectors retain a strong Bridgeport signature, whereas the north--south differences farther east show where coastline location alone provides only partial source discrimination.}
  \label{fig:inverse-attribution}
\end{figure}

Having shown that the source-dependent geographic pattern persists in the matched contemporary simulations, we next use the 2012 monthly first-peak release ensembles to address a complementary inverse question: given a modeled nearshore detection event in a particular LIS coastline sector, which of the six release locations is the most probable source? To represent a meaningful nearshore detection rather than a brief shoreline passage, we define a particle event as 12 hr of continuous residence within 3 km of the coastline and within the same nearshore detection region. This event-based formulation treats sustained or recurrent coastal residence as repeated opportunities for nearshore detection by allowing a particle that remains in the same region for multiple consecutive 12-hr intervals to contribute multiple non-overlapping events. For example, a particle that remains continuously within the same nearshore region for 25 hr contributes one event at 12 hr and a second event at 24 hr. Event detection begins immediately after release, making 12 hr the earliest possible event time, and the event location is defined as the particle position at the end of each qualifying 12-hr interval. If the particle leaves the nearshore band or enters a different detection region, the residence interval is reset. The analysis therefore considers particle events rather than unique particles, allowing a single trajectory to represent repeated opportunities for nearshore detection during sustained or recurrent coastal residence. Particles are released at the first circulation peak of each month in 2012. We restrict the analysis to events occurring within the first 300 hr after release because the total number of particles remaining near the shoreline reaches a local minimum at approximately 300 hr (see Fig.~S21 in the Supplementary Materials). Beyond this time, a substantial fraction of the particles is exported from LIS toward Block Island Sound, located immediately east of LIS (Fig.~\ref{fig:tide}), with some continuing toward the Atlantic Ocean.

For each release source $s$ and nearshore detection region $d$, the forward simulations first provide the event count $N_{sd}$, defined as the total number of qualifying 12-hr nearshore events generated in region $d$ by particles released from source $s$. Because a single particle can contribute multiple non-overlapping events, the source-specific event rate is defined as $\lambda(d\mid s)=N_{sd}/N_s^{\mathrm{rel}}$, where $N_s^{\mathrm{rel}}$ is the total number of particles released from source $s$ across the 12 monthly first-peak ensembles. Consistent with the equal number of particles released from each source, a uniform prior $P(s)=1/6$ was assumed. Bayes' rule was then applied using these event rates as likelihood weights to calculate the event-conditioned posterior source probability, $P(s\mid d,\mathcal{E})=\frac{\lambda(d\mid s)P(s)}
{\sum_{s'}\lambda(d\mid s')P(s')}$, where $\mathcal{E}$ denotes the occurrence of a qualifying nearshore event. Under equal release numbers and uniform source priors, this expression reduces to
$P(s\mid d,\mathcal{E})=\frac{N_{sd}}{\sum_{s'}N_{s'd}}$. This inversion converts the forward event-generation rate, $\lambda(d\mid s)$, into the source-attribution probability for a detected particle event without requiring a separate backward particle-tracking simulation. Figure~\ref{fig:inverse-attribution}(a) defines the six nearshore detection regions, formed by separating the longitudinal coastline sectors into north/upper- and south/lower-shore bands, while Figure~\ref{fig:inverse-attribution}(b) presents the resulting row-normalized posterior probabilities $P(s\mid d,\mathcal{E})$, hereafter abbreviated as $P(s\mid d)$. The resulting matrix therefore provides a coastline-conditioned, spatial-only baseline for inverse particle-event source attribution.

The posterior matrix reveals a clear geographic transition in source attribution. Nearshore detections along the western LIS north and south shores retain a strong Bridgeport signature, with Bridgeport accounting for 0.69 of the posterior probability in both regions. In the central LIS, source posteriors are distributed primarily among the three central-LIS release sites, indicating that detection geography can identify a central source group but provides weaker discrimination among individual sources. Farther east, the attribution patterns become more distributed and increasingly shore-dependent, with eastern-LIS detections showing substantial contributions from Old Saybrook and Niantic. Thus, the spatial-only inversion retains a relatively strong source signal in western LIS, whereas source discrimination becomes weaker and more dependent on shoreline location toward the eastern mixing corridor. This geographic transition is consistent with the stronger finite-time stretching and cross-sound redistribution near The Race, which can mix particles originating from different release locations before they reach the coastline.

\begin{figure}[htbp]
  \centering
  \includegraphics[width=1\textwidth]{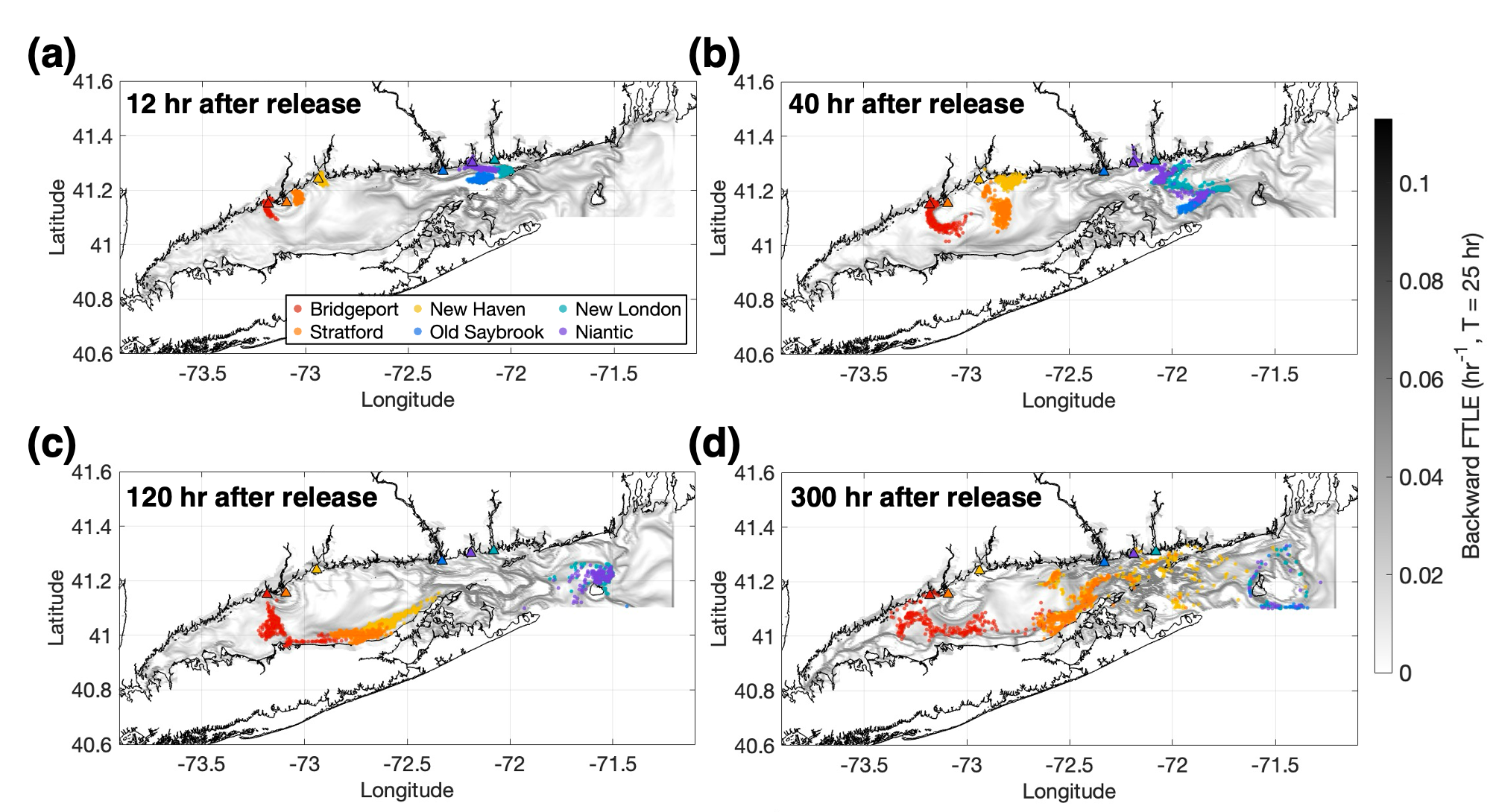}
  \caption{\textit{Particle distributions overlaid on backward FTLE fields following release in January 2012.} Particle positions are shown at (a) 12, (b) 40, (c) 120, and (d) 300 hr after release, with many particles remaining close to prominent FTLE ridges. Darker regions correspond to higher FTLE values, indicating stronger Lagrangian stretching and potentially enhanced mixing. Particles that moved beyond the spatial extent of the FTLE domain are not shown. }
  \label{fig:ParticleFTLE}
\end{figure}

Fig.~\ref{fig:ParticleFTLE} further illustrates how the transport processes underlying this geographic transition develop over time. During the earlier stages of dispersion (12 and 40 hr), particles remain relatively close to their release locations, with many particle clouds beginning to stretch along nearby FTLE ridges. At later stages (120 and 300 hr), the source-dependent pathways become more distinct. Particles released from central-LIS sources disperse primarily eastward along the Sound and along its southern shoreline, whereas particles from eastern-LIS sources interact with the dense FTLE ridge network near The Race and enter Block Island Sound, with some continuing toward the Atlantic Ocean beyond the plotted domain. This contrast is consistent with the lower mean FTLE and more anisotropic, along-sound transport in western and central LIS, which can preserve geographic source signatures over longer distances. In eastern LIS, higher FTLE is associated with stronger stretching and cross-sound redistribution, increasing the overlap among particles from different release locations and producing more mixed and shore-dependent source posteriors. Monthly mean area-weighted FTLE for western, central, and eastern LIS is shown in Fig.~S22 of the Supplementary Materials. These patterns are consistent with a contribution from the underlying transport dynamics in addition to geographic proximity and source configuration. Because the inverse analysis is based on 300-hr trajectories initialized at the first circulation peak of each month in 2012, the probabilities in Fig.~\ref{fig:inverse-attribution}(b) are conditional probabilities among the six modeled sources and should not be interpreted as estimates of actual environmental source loading or absolute export flux.

Building on this baseline, the regional predictor $d$ can be extended to a higher-dimensional feature vector $\mathbf{x}$ containing continuous event longitude and latitude, month, tidal phase, elapsed time, local velocity, FTLE, and other forcing variables. As one example of how such information can be incorporated into source attribution, Supplementary Material Section S2 implements a probabilistic machine-learning classifier to estimate $P(s\mid\mathbf{x})$. The regional source probability is retained as a statistical offset, while the event-level features provide additional geographic and dynamical information. In this supplementary implementation, a physics-guided, ridge-regularized multinomial logistic classifier is used to estimate the source probability for each particle event. This approach is computationally efficient because, once the physics-derived trajectory features are generated, model fitting and prediction require only a relatively small multinomial-logit model. It therefore avoids the large parameter sets, iterative representation learning, and specialized hardware commonly associated with CNNs, as well as the computationally intensive equation-residual optimization used in PINNs. The approach is particularly suitable for the present event-level tabular dataset, which consists of physically meaningful trajectory diagnostics rather than images. It also provides directly interpretable class probabilities, remains stable for moderately sized datasets, and can be trained and evaluated efficiently across multiple validation periods. To evaluate this example, Supplementary Material Section S2 uses a stringent out-of-year experiment in which the classifier is trained only on the complete 2012 dataset and then applied to particle events detected from October 2025 through July 2026. Incorporating physics-guided source-reachability features—derived by integrating the Eulerian velocity field backward from each detection event and calculating trajectory-based distances to the six candidate sources—increases the top-1 and top-2 prediction accuracies from 40.5\% and 73.6\% for the geographic baseline to 56.2\% and 80.4\%, respectively (see Fig.~S23 of the Supplementary Materials).

\section{Conclusions and Outlooks}

Short-term dispersal of floating plastic particles in LIS is governed by a hierarchy of spatial and temporal controls. Release location along the Connecticut shoreline provides the first-order control, while month-specific surface forcing and tidal phase modulate the resulting transport footprint. Central-LIS releases remain comparatively retentive and strongly aligned with the east--west axis of the Sound, with their along-sound to cross-sound MSD ratios reaching approximately 80--100 at selected times during the 120-hr transport period. In contrast, releases from Niantic and New London enter the energetic eastern-entrance corridor near The Race, where enhanced shear produces broader, more nearly isotropic dispersion, with along-sound to cross-sound MSD ratios remaining below 20. The Race therefore marks a transition from comparatively retentive central-LIS tidal sloshing to rapid mixing and potential export through eastern LIS.

Month-specific flow states modify this persistent geographic contrast without reversing it. Within the analyzed 2012 windows, April produced broader cross-sound spreading, July favored elongated along-sound particle clouds, October produced comparatively compact or more isotropic endpoint distributions, and January provided the winter reference condition. Release timing within the tidal cycle further changed particle-cloud size, orientation, and displacement, but did not erase the persistent contrast between central- and eastern-LIS transport regimes. Consistent with these particle results, backward-FTLE calculations revealed a persistent attracting ridge network anchored near The Race across all four seasonal windows. The spatial co-location of these modeled tidal-shear structures with chlorophyll-\textit{a} fronts in MODIS-Aqua imagery provides an independent consistency check, although the daily, cloud-limited satellite record does not permit strict point-by-point validation (see Supplementary Materials, Section S3, for details of the satellite chlorophyll-\textit{a} analysis).

The matched 2025-2026 simulations further showed that the contrast between central- and eastern-LIS transport regimes persists under more recent hydrodynamic conditions. However, the magnitude and direction of the interannual changes differed between central LIS sources and eastern LIS sources, and neither mean surface speed nor kinetic energy varied consistently with particle dispersion. These comparisons therefore support the robustness of the source-location mechanism but should be interpreted as evidence of source-dependent interannual hydrodynamic variability, not as a climate-change trend.

Finally, inversion of the forward particle ensembles demonstrates both the potential and limitations of coastline-based source attribution. Western-LIS detections retain a strong Bridgeport signature, whereas source posteriors become more broadly distributed toward central and eastern LIS, consistent with stronger stretching and cross-sound redistribution near The Race. Nearshore location therefore provides a useful baseline for source attribution, but additional dynamical information is needed in strongly mixed sectors. As one example of extending this spatial baseline, Supplementary Materials, Section S2 implements a physics-guided, ridge-regularized multinomial logistic classifier to estimate the source probability for each particle event using additional geographic and dynamical information. This example illustrates how continuous coastline position can be combined with month, tidal phase, elapsed travel time, local velocity, FTLE, source-reachability metrics, and realistic source-loading priors to improve inverse tracking beyond location alone. More broadly, the results suggest that monitoring and mitigation strategies should distinguish north- and south-shore retention zones from the eastern mixing and export corridor near The Race.

Future work should extend this framework to three-dimensional LIS simulations that account for particle buoyancy, biofouling, vertical mixing, wind and wave forcing, and particle-specific properties. Multi-year simulations spanning contrasting river-discharge conditions and storm years, together with in situ plastic observations and higher-cadence ocean-color measurements, would provide stronger constraints on particle transport and the relationship between FTLE ridges and surface fronts near The Race. This framework could also be applied to other water bodies, such as the Great Lakes, to examine how shoreline geometry, river inflows, and within-lake circulation govern plastic transport and source identifiability.

\section*{Author contributions, funding, and acknowledgments}
\begin{itemize}
  \bi{CRediT author statement:}{L.\ Feng --- methodology, software, formal analysis, visualization, writing--original draft; J.\ Ni --- methodology (LCS/FTLE), formal analysis; S.\ Jung --- conceptualization, supervision, funding acquisition, writing--review \& editing.}
  \bi{Funding:}{This work was supported by the U.S. National Oceanic and Atmospheric Administration (Grant No. NOAA-NA24OARX417C0598-T1-01).}
  \bi{Acknowledgments:}{We thank the NECOFS/FVCOM team for providing the hydrodynamic fields, NASA OB.DAAC for providing the MODIS-Aqua ocean-color data, and Drs.\ Haji, Peterson, and DiBenedetto for valuable discussions and collaboration. }
  \bi{Data availability:}{FVCOM/NECOFS output and MODIS-Aqua L2 are publicly archived; particle-tracking and FTLE code are available from the authors upon reasonable request.}
  \bi{Competing Interests:}{The authors declare no competing interests.}
  {\bi{Notes:}During this work, the authors used ChatGPT (OpenAI) to assist with developing, revising, and debugging code for data analysis and visualization. The authors reviewed and tested the resulting code, verified the outputs, and take full responsibility for the methods and results reported in this study.}

\end{itemize}

\bibliographystyle{unsrt}
\bibliography{references}

\clearpage


\section*{Supplementary material}

# Supplementary Materials
# Where Did the Particles Come From? Hydrodynamic Controls on Particle-Source Attribution in Long Island Sound


Leyun Feng[1], Jinkun Ni[2], and Sunghwan “Sunny” Jung[1,*]

[1] *Department of Biological and Environmental Engineering, Cornell University, Ithaca, NY 14853, USA*
[2] *Department of Mathematics, University of Illinois Urbana–Champaign, Champaign, IL 61820, USA*

[*] Corresponding author. sj737@cornell.edu


December 18, 2026

## 1. Supplementary Section 1: Materials and Methods

### 1.1 Flow and mixing analysis

FVCOM surface velocities from the 2012 and contemporary meshes were sampled onto a common $0.02^\circ$ grid. Points farther than 3 km from either native mesh were excluded. Mean speed, mean specific kinetic energy, mean-flow kinetic energy, and temporal eddy kinetic energy were calculated over the common LIS domain and within 20 km of New Haven and Niantic. Mean specific kinetic energy was defined as $K = \frac{1}{2}\langle u^2 + v^2 \rangle$, where $u$ and $v$ are the eastward and northward surface-velocity components, respectively. Monthly air temperature, precipitation, and wind at Bridgeport and Groton–New London were obtained from NOAA NCEI daily summaries.

The shoreline boundary and FVCOM velocity-node distribution were used to construct a water mask for the Long Island Sound domain. A separate offshore-basin mask was then defined by retaining only grid cells located more than 5 km from the shoreline. This mask allowed the circulation calculation to focus on the interior Sound rather than nearshore boundary effects or open-Atlantic contamination. The hourly surface velocity fields were interpolated from the unstructured FVCOM nodes onto a regular Eulerian grid, and the masked domain was used for the offshore circulation diagnostic.

At each hourly time step, the vertical component of relative vorticity was computed from the interpolated horizontal velocity field as $\omega = \frac{\partial v}{\partial x} - \frac{\partial u}{\partial y}$, where $x$ and $y$ are the eastward and northward spatial coordinates, respectively. Offshore circulation was then estimated by integrating the masked vorticity field over the offshore region. The resulting circulation time series was detrended by removing its temporal mean and analyzed using a Fast Fourier Transform. The single-sided amplitude spectrum was converted from frequency to period, and the dominant peak near 12.4 hr confirmed the semidiurnal $M_2$ tide as the primary periodic forcing in the LIS surface-flow field, as shown in Fig. 1(c).

Backward FTLE fields were computed from the hourly FVCOM surface velocity fields to identify attracting transport structures in LIS [1,2]. In the MATLAB workflow, surface velocities were first converted from m/s to degrees per hour for trajectory integration in geographic coordinates. A regular FTLE grid was initialized over the LIS domain, and grid points outside the water mask were excluded. For each valid start frame, virtual particles were integrated backward for 25 hr using a fourth-order Runge–Kutta scheme. The resulting flow-map deformation was used to construct the Cauchy–Green strain tensor, and the FTLE was calculated from its largest eigenvalue [1,3]. Ridges of elevated backward FTLE were interpreted as candidate attracting transport structures that organize surface convergence and stretching [2,4].

## 1.2 Lagrangian particle tracking

Surface microplastics were represented as quasi-passive Lagrangian particles transported by the hourly FVCOM surface velocity field. Instead of solving transport on a fixed concentration grid, individual particle positions were updated directly in geographic coordinates. At each time step, the surrounding FVCOM velocity field was interpolated to each particle location, and the particle position was advanced using the local horizontal velocity.

For the main directional-dispersion simulations, a single cohort of 300 particles was released from each of the six LIS coastal source locations. The initial particle positions were randomly perturbed around each source to avoid artificial overlap at a single point. The six-source setup was used consistently across seasonal windows so that differences in particle fate could be attributed to central- versus eastern-Sound source position and month-specific LIS surface flow rather than changes in release configuration.

A stochastic random-walk term was added to represent unresolved horizontal diffusion below the FVCOM grid scale. The horizontal diffusivity was set to $D = 5.0\,\mathrm{m^2\,s^{-1}}$. At each time step, the diffusive displacement was scaled as $\sqrt{2D\Delta t}$ and converted into geographic-coordinate units before being added to the advective displacement. A shoreline reflection, or “bounce,” boundary condition was applied when particles crossed outside the LIS water domain. The water boundary was represented using an alpha-shape triangulation based on the FVCOM water nodes; particles that moved outside the domain were reflected back relative to their previous valid position.

Particle trajectories were tracked for 120 hr after release for the main dispersal comparison. This five-day integration window is long enough to include multiple semidiurnal tidal cycles while still focusing on short-term surface transport pathways relevant to source attribution and early-stage microplastic dispersal.

To test whether release timing affects dispersal, additional phase-anchored ensemble simulations were performed. Release times were identified from the offshore circulation time series and grouped into four tidal phases: local circulation peak, downward mid-phase between a peak and the following valley, local circulation valley, and upward mid-phase between a valley and the following peak. For example, panels (A)–(D) in Fig. 1 (b) represent, in order, the local circulation peak, downward mid-phase, local circulation valley, and upward mid-phase. For each phase, particles were released from all six sources and tracked for 120 hr using the same advection, diffusivity, and shoreline-reflection settings. Because both the initial particle perturbations and the random-walk diffusion are stochastic, repeated simulations under identical flow and release conditions yield modest realization-to-realization variability. Each case was therefore repeated at least 10 times, and the results shown are representative of the resulting ensemble behavior. The resulting particle clouds and dispersion ellipses were compared across phases to evaluate timing sensitivity.

## 1.3 Dispersion metrics

Particle displacement was converted from longitude–latitude coordinates into approximate along-sound and cross-sound distances in kilometers. The along-sound component was represented by longitudinal displacement, corrected by the cosine of the mean latitude, while the cross-sound component was represented by latitudinal displacement. For each source, the mean square displacement was computed separately in the along-sound and cross-sound directions as

$$MSD_x(t) = \left\langle [x_i(T+t) - x_i(T)]^2 \right\rangle,$$

$$MSD_y(t) = \left\langle [y_i(T+t) - y_i(T)]^2 \right\rangle,$$

where $x_i(t)$ and $y_i(t)$ are the along-sound and cross-sound positions of particle $i$ at time $t$, and $\langle \cdot \rangle$ denotes averaging over all particles released from the same source.

To summarize the two-dimensional shape of each particle cloud, a $1\sigma$ dispersion ellipse was fitted at each analysis time. For each source, the covariance matrix of particle displacement was computed from

the along-sound and cross-sound particle coordinates. The eigenvectors of the covariance matrix define the ellipse orientation, while the square roots of the eigenvalues define the principal-axis lengths. Ellipse area was tracked through time as a compact measure of total particle spreading, and ellipse shape was used to distinguish elongated tide-aligned transport from more isotropic mixing.

## 1.4 Inertial-particle dispersion

The passive calculation was extended using the reduced horizontal inertial-particle model [5, 6]. Defining the slip velocity as $\boldsymbol{w} = \boldsymbol{v}_p - \boldsymbol{u}(\boldsymbol{x}_p, t)$, the implemented equations are

$$\frac{d\boldsymbol{x}_p}{dt} = \boldsymbol{u}(\boldsymbol{x}_p, t) + \boldsymbol{w}, \tag{1}$$

$$\frac{d\boldsymbol{w}}{dt} = \left(\frac{3R}{2} - 1\right)\frac{D\boldsymbol{u}}{Dt} - \frac{\boldsymbol{w}}{\tau_p}. \tag{2}$$

Here $\boldsymbol{x}_p$ and $\boldsymbol{v}_p$ are particle position and velocity, $\boldsymbol{u}$ is the FVCOM surface velocity, and $D\boldsymbol{u}/Dt = \partial\boldsymbol{u}/\partial t + (\boldsymbol{u} \cdot \boldsymbol{\nabla})\boldsymbol{u}$ is the fluid material acceleration. The particles were initialized with zero slip, $\boldsymbol{w}(0) = \boldsymbol{0}$, and the numerical implementation advances the dimensional particle response time $\tau_p$ in hours.

The density parameter is defined as $R = 2\rho_f/(\rho_f + 2\rho_p)$, where $R = 2/3$ corresponds to neutral buoyancy, $R < 2/3$ to particles denser than the fluid, and $R > 2/3$ to particles lighter than the fluid. The dimensionless Stokes number is defined as $St = \tau_p/T_{M_2}$. Because LIS transport in these simulations is dominated by the semidiurnal $\mathrm{M}_2$ tide, the characteristic flow time is taken as $T_{M_2} = 12.42$ h [7]. The sensitivity sweep used $R = 1/3$, $2/3$, and $2$, together with $St = 0.01$, $0.1$, $1$, and $0.805$. A passive-tracer calculation was included separately as the $\tau_p = 0$ reference. The linear slip-relaxation term was advanced with an exponential update using a 1-h time step. For the ensemble calculation, 150 particles were released per source and tracked for 120 h, with a horizontal diffusivity of $5\ \mathrm{m^2\,s^{-1}}$. Each ensemble case was therefore repeated at least 10 times, and the reported particle-distribution results are representative of the resulting ensemble behavior. Up to six circulation-peak releases were included in each analysis window. In contrast, the inertial FTLE calculation was deterministic and used a 25-h forward integration on a $150 \times 150$ grid.

## 1.5 Nearshore-event source attribution

For the inverse source-attribution diagnostic, we analyzed the complete monthly particle trajectories initialized at the first circulation peak of each month in 2012 and retained the first 300 hr after release. The coastline band within 3 km of the modeled LIS shoreline was divided into six detection regions: western, central, and eastern LIS, each separated into north- and south-shore sectors.

A qualifying particle event was recorded when a particle remained continuously within the same nearshore detection region for 12 h. The event time and location were assigned to the end of the 12-h residence interval. Leaving the 3-km coastal band or entering a different detection region reset the residence counter. After an event was recorded, the counter was reset at the current time; therefore, a continuous 25-h residence generated two non-overlapping 12-h events, at 12 and 24 h. Particles continued to be tracked after an event and could contribute multiple events. Consequently, the unit of analysis was a recurrent particle event rather than a unique particle or a terminal landing location.

Let $N_{sd}$ denote the number of qualifying events observed in detection region (d) among trajectories released from source (s), and let $N_s^{\mathrm{rel}}$ be the total number of released trajectories from that source. Because a trajectory can generate more than one event, we define the event-generation rate $\lambda(d \mid s) = \frac{N_{sd}}{N_s^{\mathrm{rel}}}$, which is an expected number of qualifying events per released trajectory rather than a probability over mutually exclusive endpoints. Given a source prior $\pi_s = P(s)$, the event-conditioned source posterior is $P(s \mid d, E) = \frac{\lambda(d|s)\pi_s}{\sum_{s'} \lambda(d|s')\pi_{s'}}$, where $E$ denotes the occurrence of a qualifying nearshore event. The simulations released the

same number of trajectories from every source (300 particles per source in each of 12 months), and a uniform source prior, $\pi_s = 1/6$, was used. The posterior therefore reduces to $P(s \mid d, E) = \frac{N_{sd}}{\sum_{s'} N_{s'd}}$, which is the row normalization implemented in the analysis code. This diagnostic is based on forward particle simulations and does not involve backward particle integration. It provides the spatial, detection-region-only baseline used subsequently in the machine-learning comparison.

## 2. Supplementary Section 2: Physics-informed supervised machine learning pipeline for inverse nearshore-source attribution

We build a physics-informed supervised machine learning pipeline for inverse nearshore-source attribution. The problem is framed as a multiclass classification task (6 source classes) where each particle-event is a sample. A 300-hour backward-integrated trajectory generates physics-derived features (source-distance features, FTLE summaries, flow statistics), then a multinomial logistic regression (maximum-likelihood / cross-entropy training) with a region-conditioned offset prior is fitted. The model uses L2 regularization (ridge penalty), and the training-test split is a temporal domain-transfer setup (train on all months in 2012, test on Oct 2025 to Jul 2026). Model robustness is evaluated with standard ML metrics such as Top-1 / Top-2 accuracy, class precision/recall/F1, log loss, and confusion matrix / per-region confusion diagnostics. For each particle-event, backward integration is performed by a 1-hour Euler step:

$$\mathbf{x}_{k+1} = \mathbf{x}_k - \mathbf{u}(\mathbf{x}_k, t_k)\Delta t, \quad \Delta t = 1 \text{ hour}, \quad k = 0, \ldots, 300 - 1$$

where $\mathbf{x}_k$ is particle position at step $k$ (in model coordinates, e.g., longitude/latitude or projected coordinates), $\mathbf{u}(\mathbf{x}_k, t_k)$ is the velocity vector at that position and time, and $k$ is the time-step index. Event features are extracted along the trajectory (e.g., source distances, FTLE summaries, region-based hydrodynamic statistics, etc.). The target label is the source index $s$, and the detection/landing nearshore region is $r$. A region-conditioned baseline prior is estimated by Laplace smoothing:

$$p_0(s \mid r) = \frac{n_{r,s} + \alpha}{\sum_{j=1}^{K} n_{r,j} + K\alpha}, \quad \alpha = 1, \; K = 6$$

where $n_{r,s}$ is the number of training samples from source $s$ in region $r$, and $K$ is the total number of sources ($K = 6$). The final predictor is an offset-multinomial-logit model:

$$\eta_{is} = \log p_0(s \mid r_i) + \beta_{0s} + \mathbf{z}_i^\top \beta_s, \qquad P(y_i = s \mid \mathbf{z}_i, r_i) = \frac{\exp(\eta_{is})}{\sum_{m=1}^{K} \exp(\eta_{im})}$$

where $i$ indexes particle-events, $y_i$ is the true source label, $\mathbf{z}_i$ is the feature vector for event $i$, $r_i$ is that event's nearshore region, $\beta_{0s}$ is the class intercept, and $\beta_s$ is the class coefficient vector. Model estimation uses ridge regularization:

$$\mathcal{L} = -\frac{1}{N} \sum_{i=1}^{N} \log P(y_i \mid \mathbf{z}_i, r_i) + \frac{\lambda}{2} \sum_s \|\beta_s\|_2^2$$

with $N$ training samples and regularization strength $\lambda$, where intercept terms are typically excluded from penalization. Model selection is done on the training period (e.g., leave-one-month-out logic), and then final metrics on the held-out 2025–2026 event set are reported. Output includes prediction accuracy, top-1/top-2 scores, class-wise precision/recall/F1, log loss, and confusion diagnostics over regions and months.

Compared with a baseline model based only on source probability $p_0(s \mid r)$ (without physics-derived trajectory features), where $s$ is the source class (one of the six candidate source regions) and $r$ is the nearshore detection/landing region of the particle-event used for conditioning, the proposed physics-informed machine learning model improves both overall attribution skill and ranking quality: Top-1 accuracy increases from

40.5% to 56.2% , and Top-2 accuracy increases from 73.6% to 80.4% (see Fig. 23 in Supplementary Materials). In this sense, the added transport features are not just auxiliary; they provide measurable predictive value beyond prior location probabilities. This result indicates that embedding Lagrangian transport physics into the learning framework substantially strengthens generalization to the 2025–2026 period, especially for ambiguous events where regional prior alone is insufficient.

## 3. Supplementary Section 3: Independent satellite check of the tidal mixing structure

Daily MODIS-Aqua Level-2 ocean-color data (MODISA_L2_OC) from 2012 were used to assess whether the modeled semidiurnal tidal-shear structures were consistent with observable surface fronts. The dataset provides satellite-derived surface chlorophyll-*a* (Chl-*a*) concentration, which is commonly used as a proxy for the biomass and spatial distribution of phytoplankton [8]. Chlorophyll-*a* (Chl-*a*) fields were regridded onto a 1-km LIS grid, and partly cloudy overpasses containing at least 1500 valid pixels were retained [8]. For each satellite overpass, a 24-h backward FTLE field was computed from the FVCOM velocities, ending at the corresponding observation time. The FTLE fields were compared with the Chl-*a* gradient magnitude, $|\nabla \mathrm{Chl}|$, using Spearman correlation, ridge–front co-location, and receiver-operating-characteristic (ROC) skill, summarized for individual dates and across the full year.

The modeled backward 24-h FTLE ridges computed from the FVCOM fields spatially co-locate with chlorophyll-a fronts ($|\nabla \mathrm{Chl}|$) in daily MODIS-Aqua imagery, especially along the energetic eastern Sound between Niantic, New London, and The Race. As shown in Supplementary Fig. 24, modeled attracting ridges occupy the same eastern corridor as several sharp chlorophyll-a filaments. This qualitative correspondence is consistent with both fields responding to tidal shear near The Race, although cloud gaps and the mismatch between daily imagery and the semidiurnal tide limit point-by-point agreement.

The comparison should, however, be interpreted as an observational consistency check rather than a strict validation metric. Daily satellite sampling does not resolve the approximately 12-h tidal cycle, and cloud cover over the narrow Sound produces sparse and filamentary observations. Consequently, single-snapshot Spearman correlations were generally weak and pixel-wise ROC skill was near chance. The principal evidence is therefore the spatial co-location of modeled FTLE ridges and observed Chl-*a* fronts, rather than point-by-point prediction of individual chlorophyll gradients.

# 4. Supplementary Figures

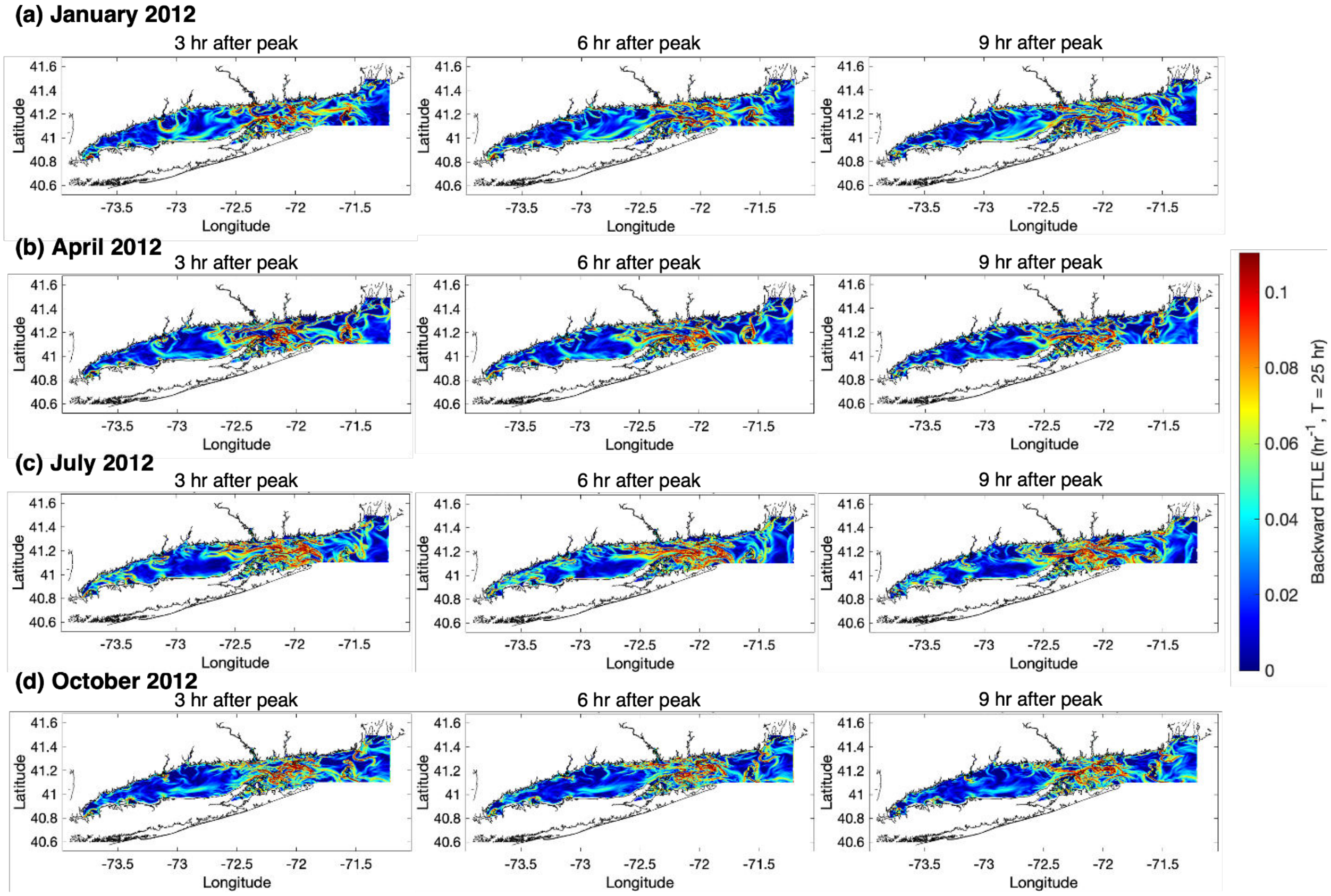



**Supplementary Fig. 1.** *Release-phase evolution of backward FTLE ridges.* FTLE fields at 3, 6, and 9 hr after a circulation peak are shown in (a) January (b) April (c) July (d) October 2012. The dense ridge skeleton near The Race recurs in all panels.

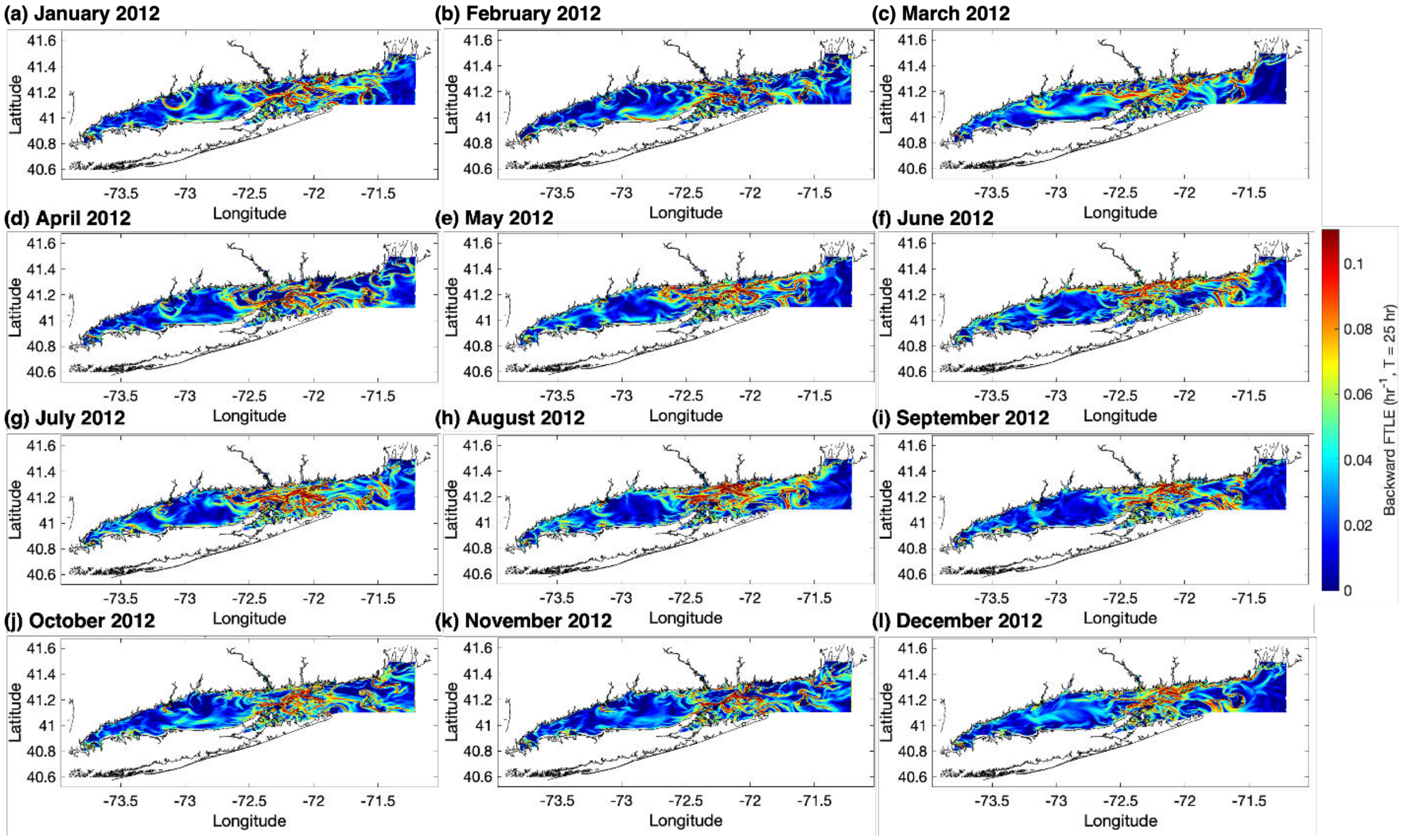


**Supplementary Fig. 2.** *Seasonal backward FTLE ridges.* (a-l) January to December in 2012. The dense ridge skeleton near The Race recurs in all seasons, confirming a topographically controlled mixing geometry. The ridge is denser in summer compared with winter.

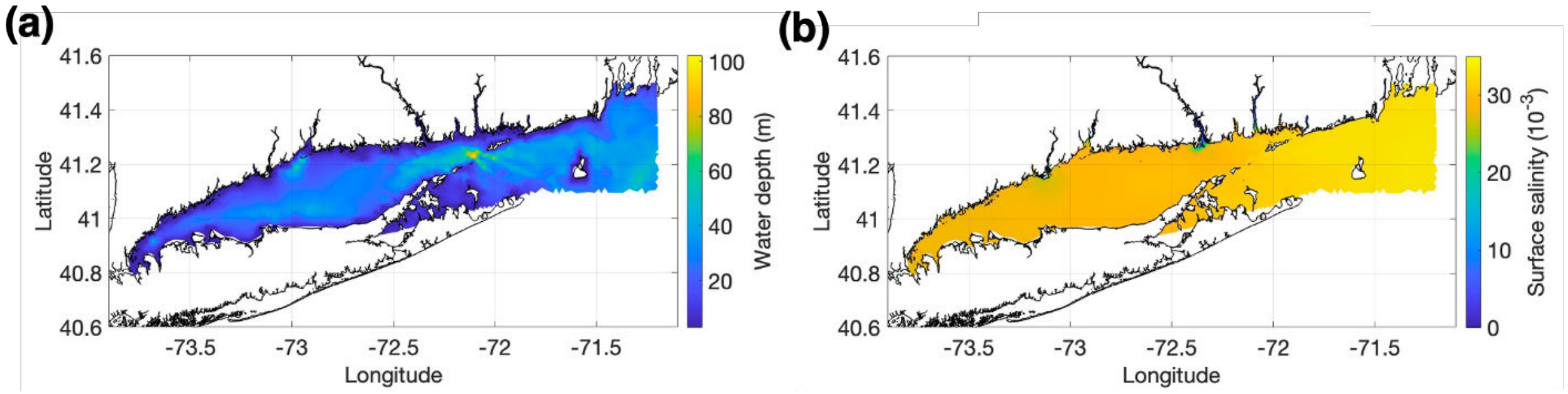


**Supplementary Fig. 3.** *LIS bathymetry and surface salinity in 2012.* (a) FVCOM bathymetry across the model domain. (b) Surface salinity at the corresponding time points shown in Fig. 3(a).

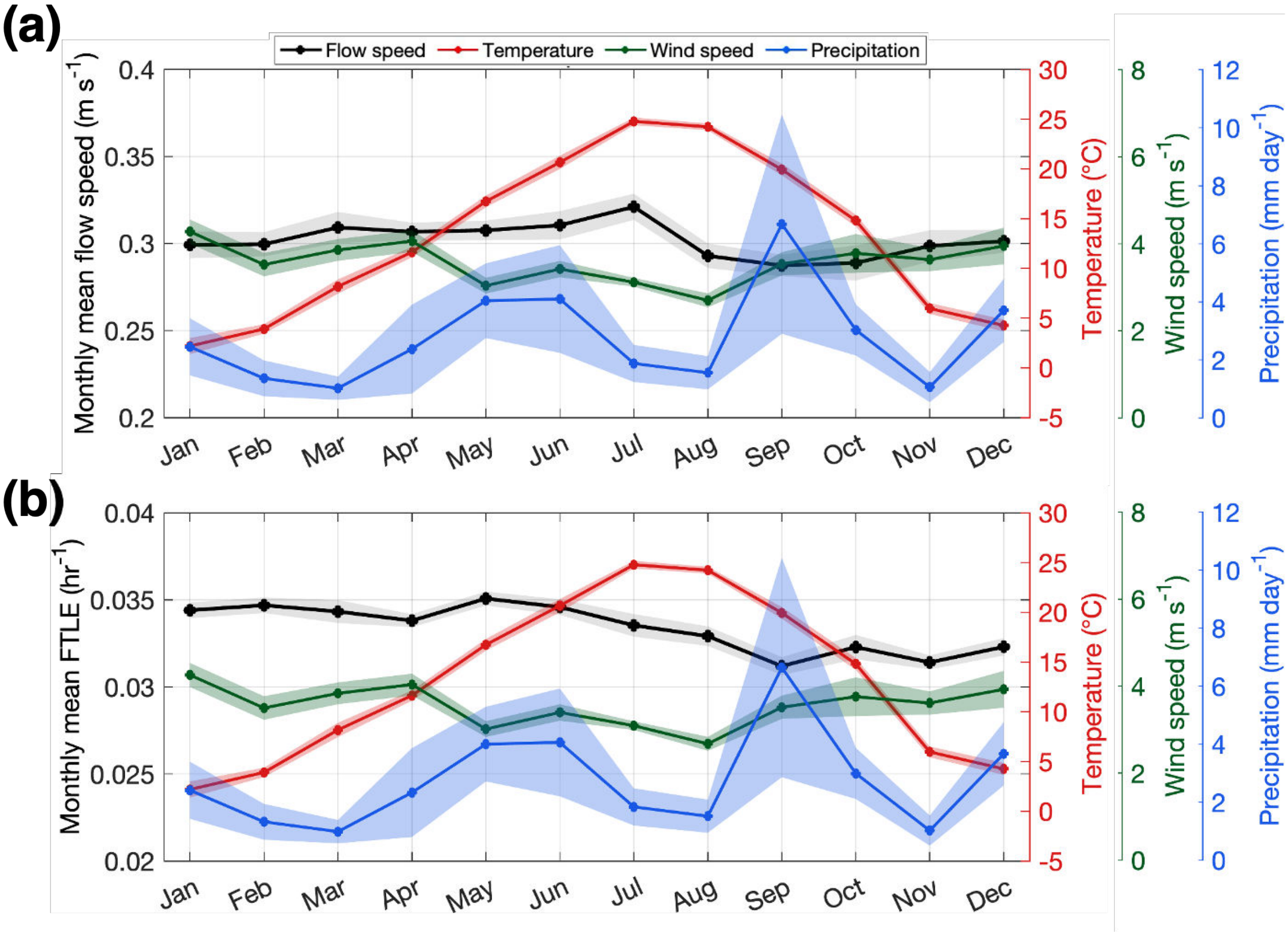


**Supplementary Fig. 4.** *Monthly LIS-wide mean flow speed and FTLE and environmental forcing in 2012.* Monthly LIS-wide mean (a) flow speed and (b) FTLE, together with air temperature, wind speed and precipitation during 2012. The shaded bands indicate the standard error of the monthly mean, calculated across daily values.

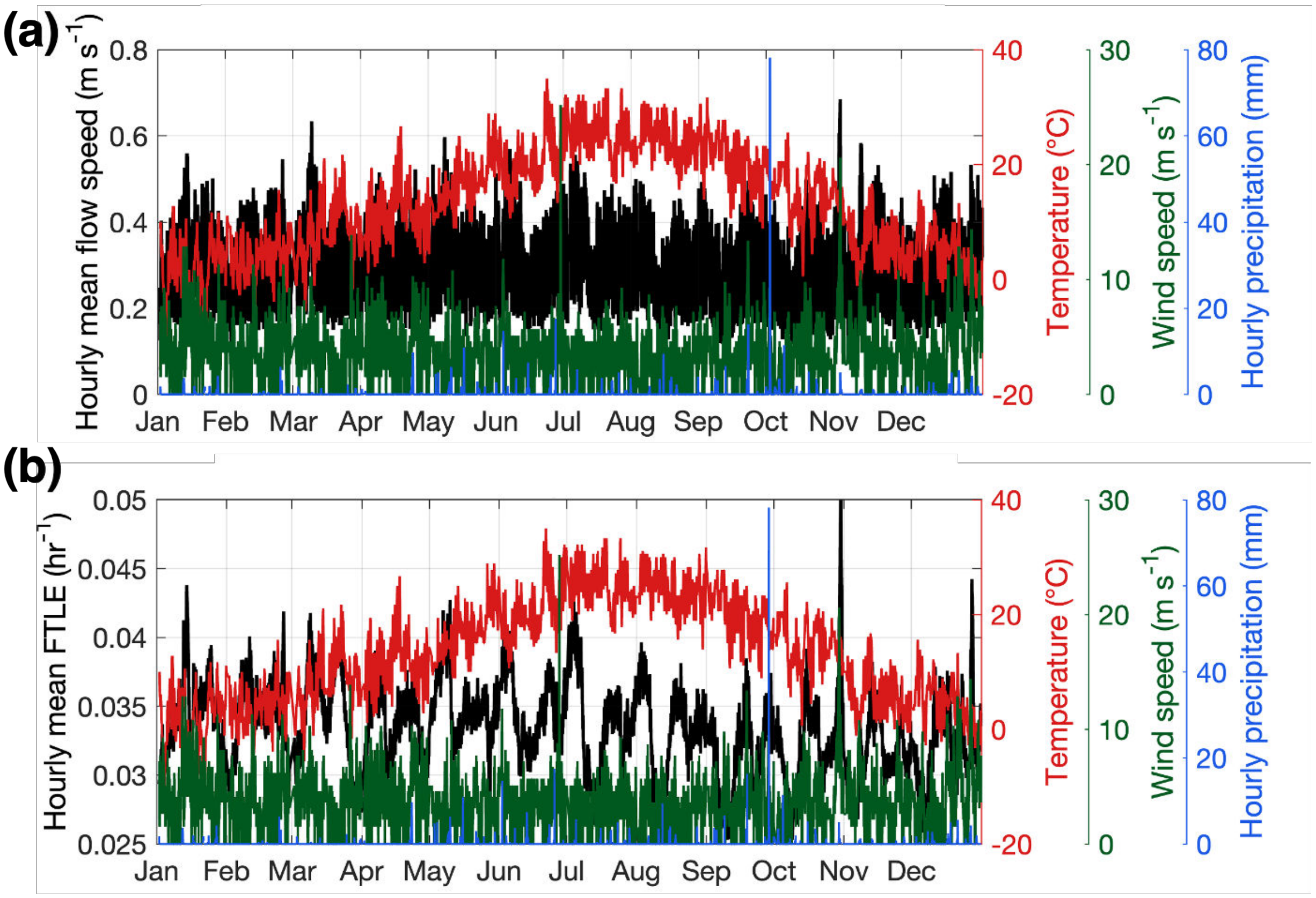


**Supplementary Fig. 5.** *Hourly LIS-wide mean flow speed and FTLE and environmental forcing in 2012.* Hourly LIS-wide mean (a) flow speed and (b) FTLE, together with air temperature, wind speed and precipitation during 2012.

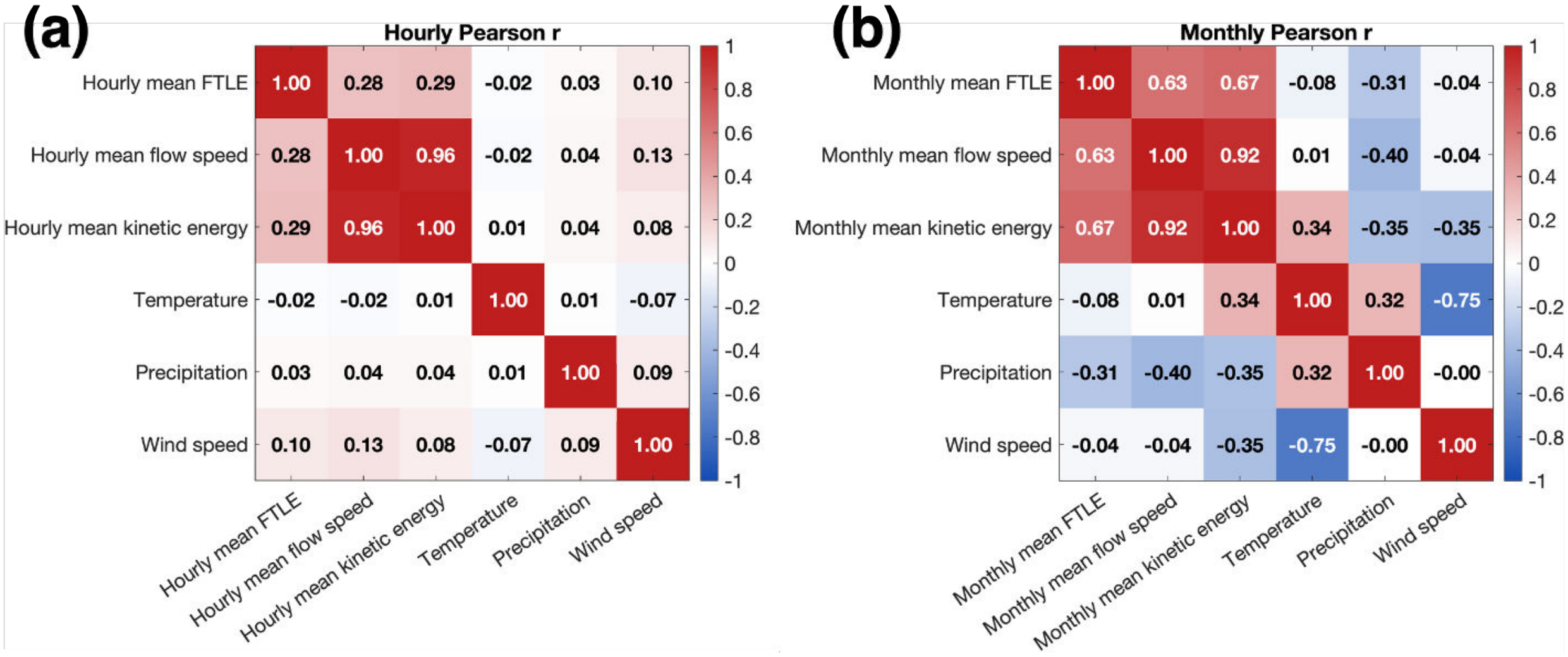


**Supplementary Fig. 6.** *Relationship between flow speed, FTLE, kinetic energy and environmental forcing in 2012.* Pearson's $r$ shows the correlations among flow speed, FTLE, kinetic energy, air temperature, wind speed, and precipitation based on (a) hourly LIS-wide data and (b) monthly mean values during 2012.

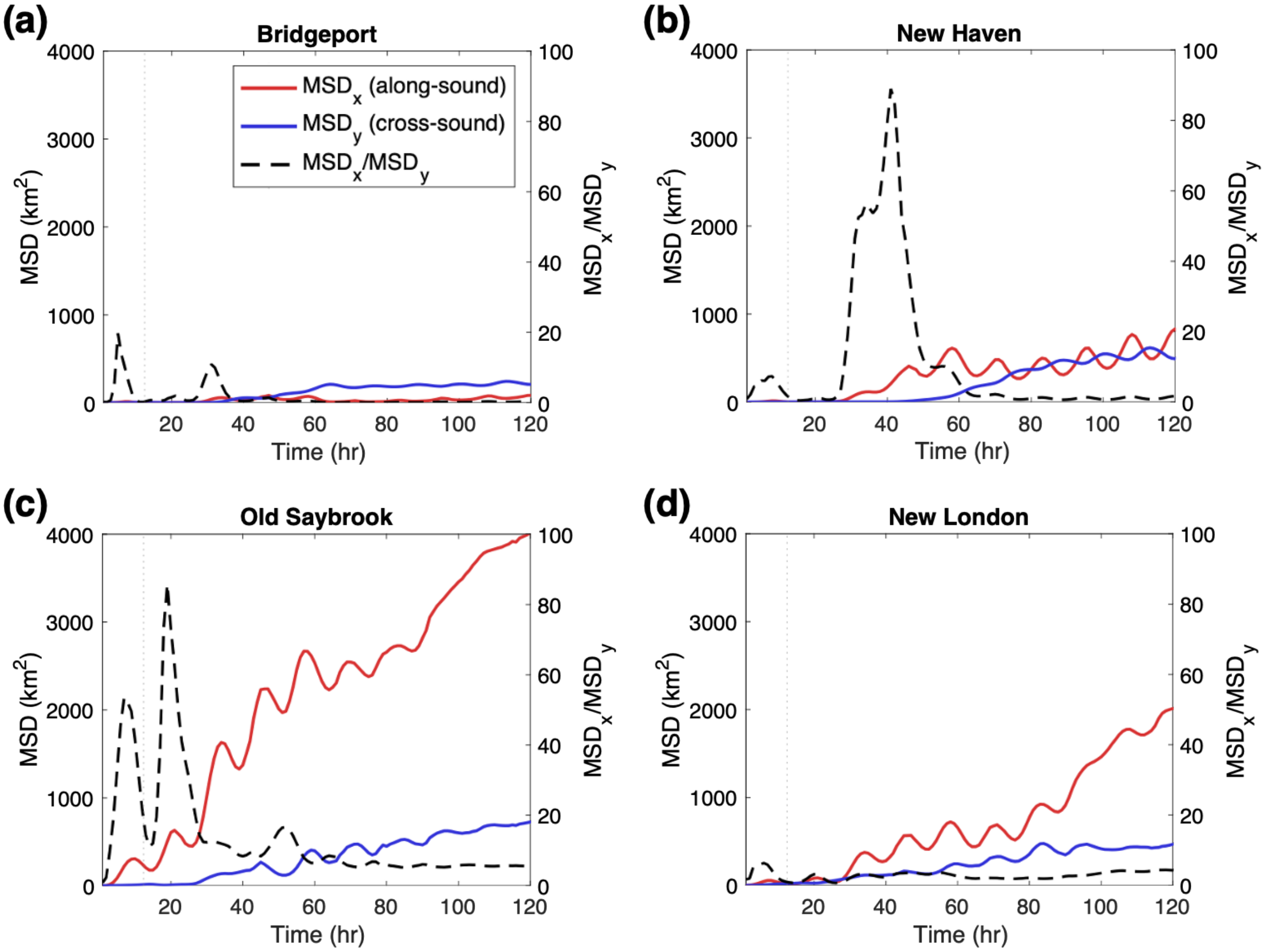


**Supplementary Fig. 7.** *Time evolution of Particle distribution MSD in January 2012.* Time evolution of the along-Sound MSD ($MSD_x$, red solid line) and cross-Sound MSD ($MSD_y$, blue solid line) for (a) Bridgeport, (b) New Haven, (c) Old Saybrook and (d) New London. The black dashed line shows the ratio $MSD_x/MSD_y$, referenced to the right-hand vertical axis.

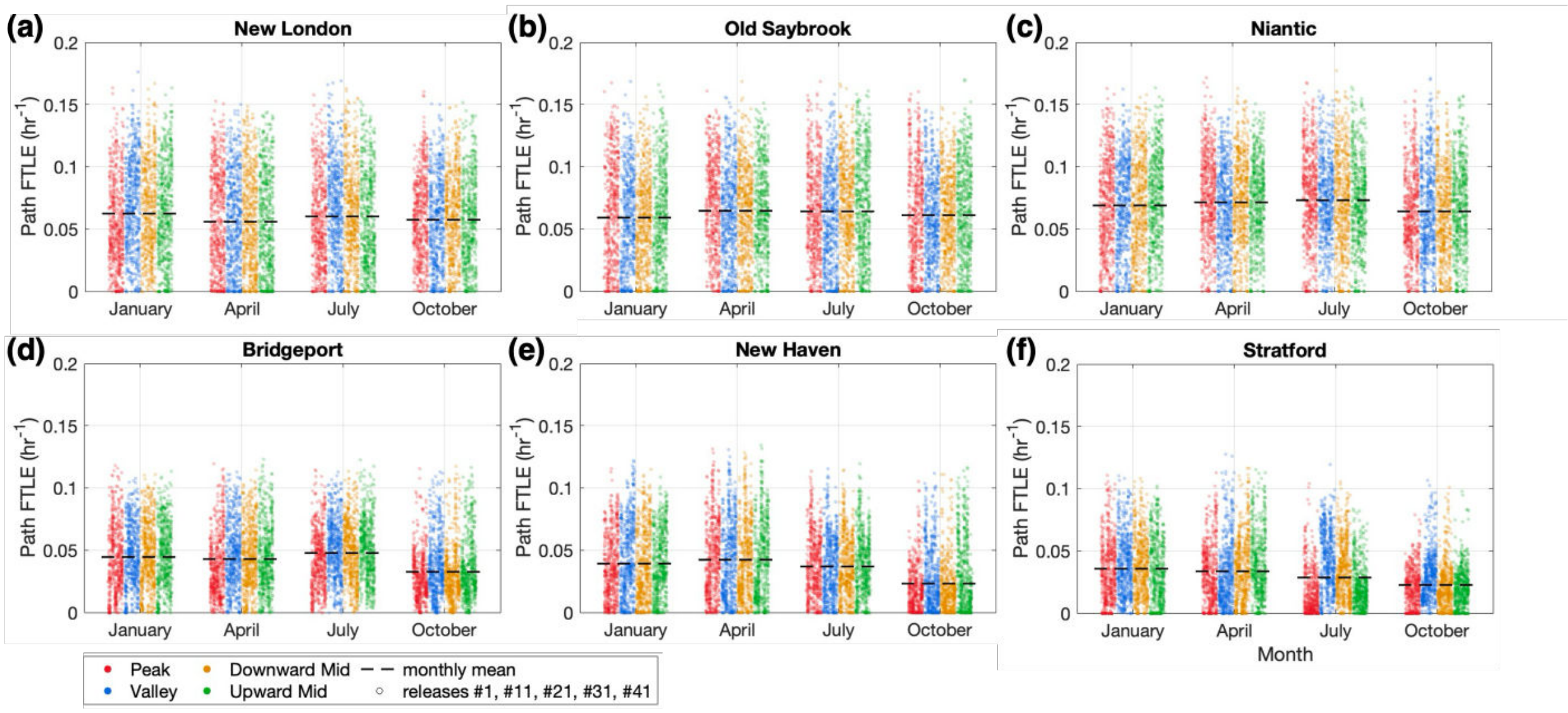


**Supplementary Fig. 8.** *FTLE sampled along particle trajectories.* Pathwise FTLE values over the 120-h transport period for particles released from (a) New London, (b) Old Saybrook, (c) Niantic, (d) Bridgeport, (e) New Haven, and (f) Stratford in January, April, July, and October 2012. For each source, month, and release phase, five representative release paths are included, and each path contributes a series of hourly FTLE measurements. Colors denote the four tidal release phases, and dashed black lines indicate the monthly mean FTLE for each source. Eastern sources generally exhibit higher pathwise FTLE values than the central-Sound sources, consistent with stronger stretching and mixing near the eastern entrance.

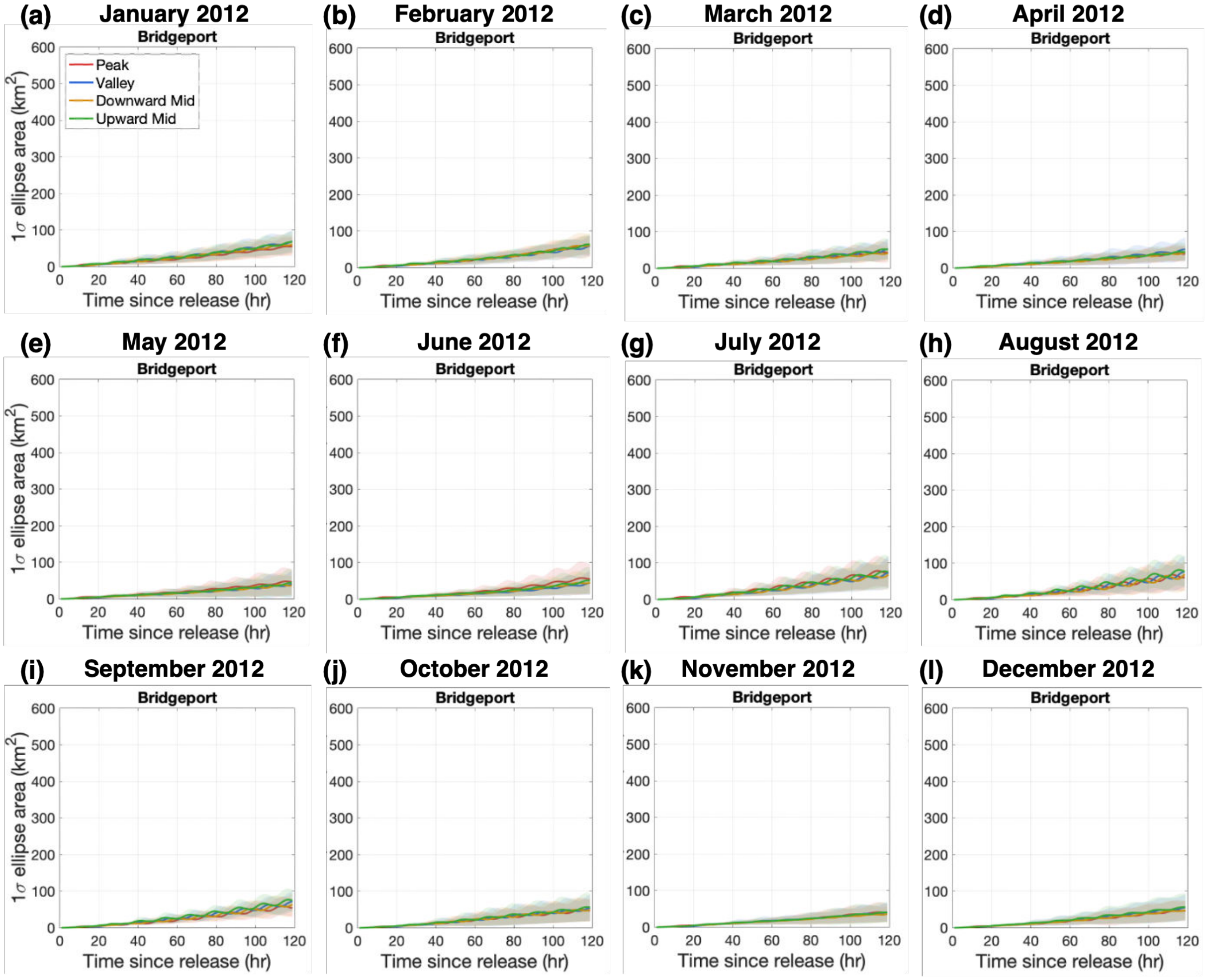


**Supplementary Fig. 9.** *Seasonal evolution of dispersion-ellipse area for Bridgeport in 2012.* Time evolution of dispersion-ellipse area over 120 hr for (a–l) January through December 2012.

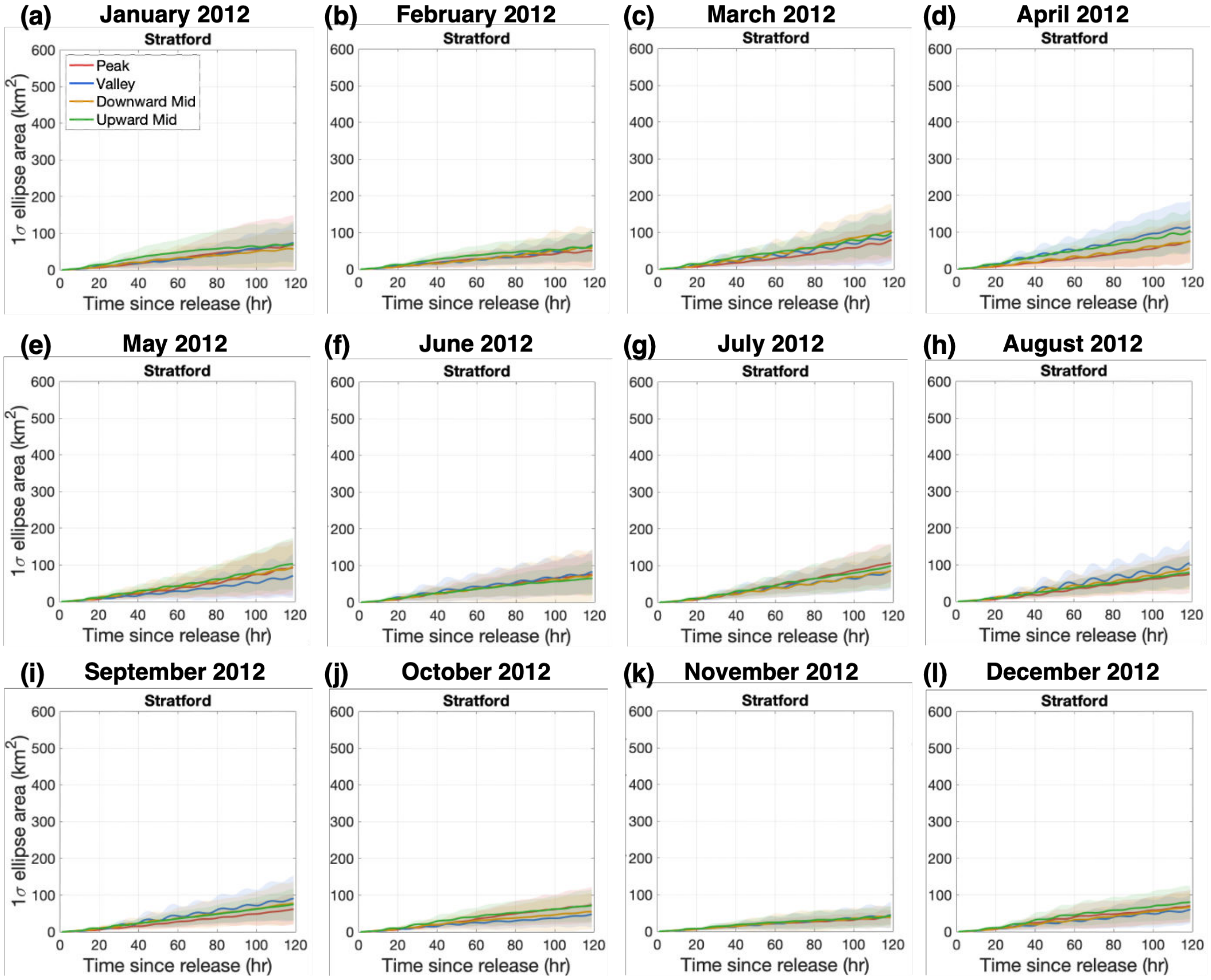


**Supplementary Fig. 10.** *Seasonal evolution of dispersion-ellipse area for Stratford in 2012.* Time evolution of dispersion-ellipse area over 120 hr for (a–l) January through December 2012.

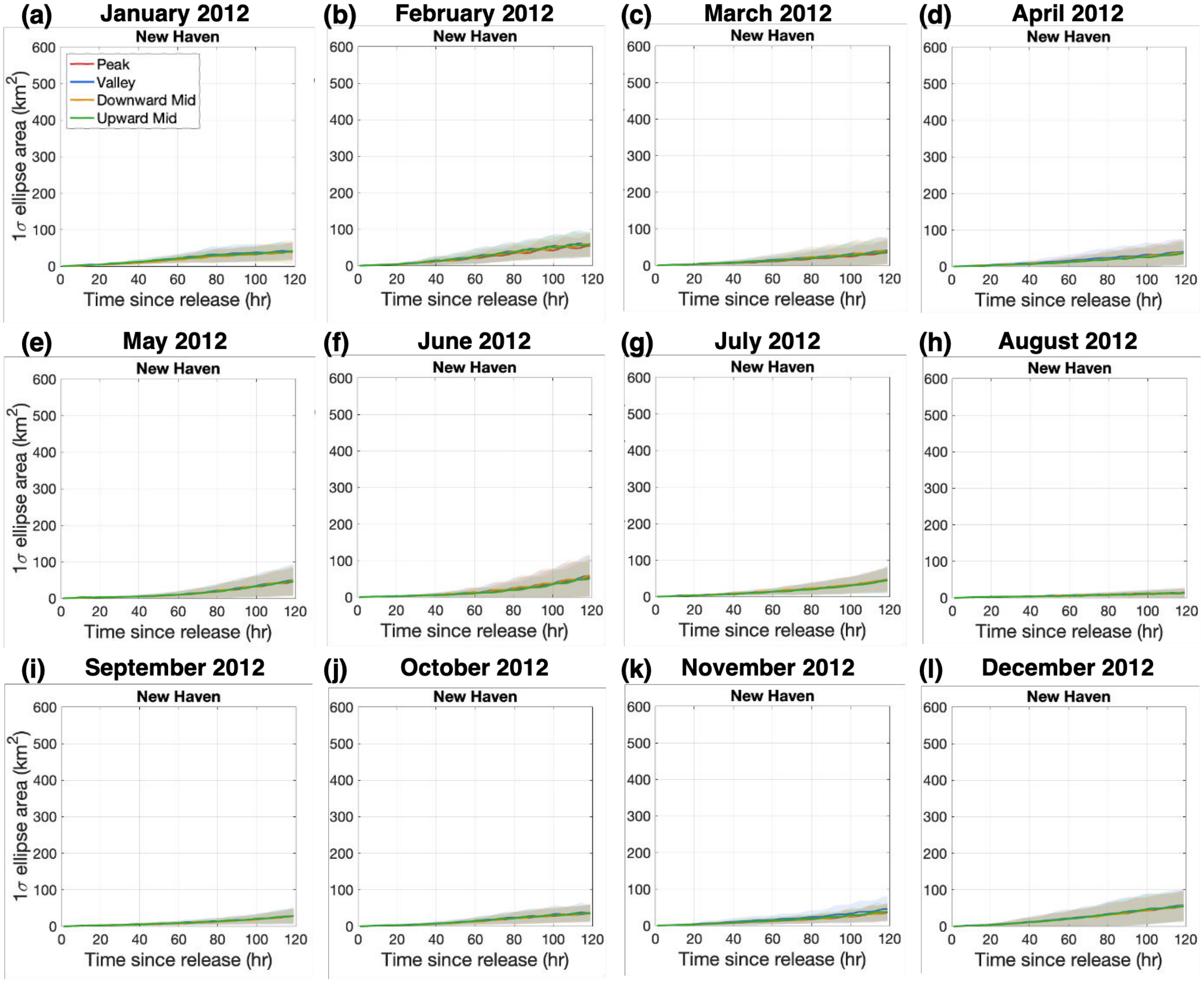


**Supplementary Fig. 11.** *Seasonal evolution of dispersion-ellipse area for New Haven in 2012.* Time evolution of dispersion-ellipse area over 120 hr for (a–l) January through December 2012.

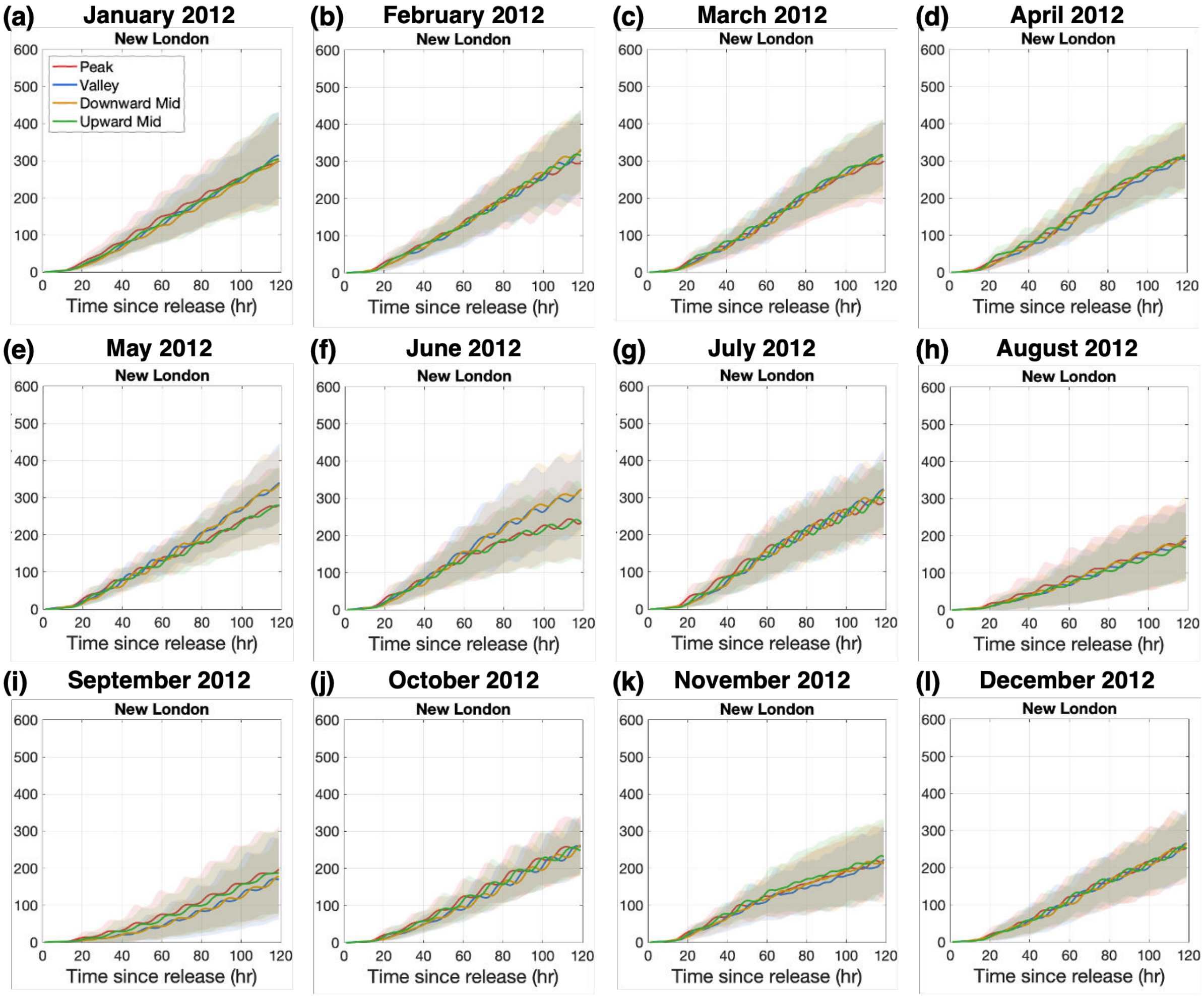


**Supplementary Fig. 12.** *Seasonal evolution of dispersion-ellipse area for New London in 2012.* Time evolution of dispersion-ellipse area over 120 hr for (a–l) January through December 2012.

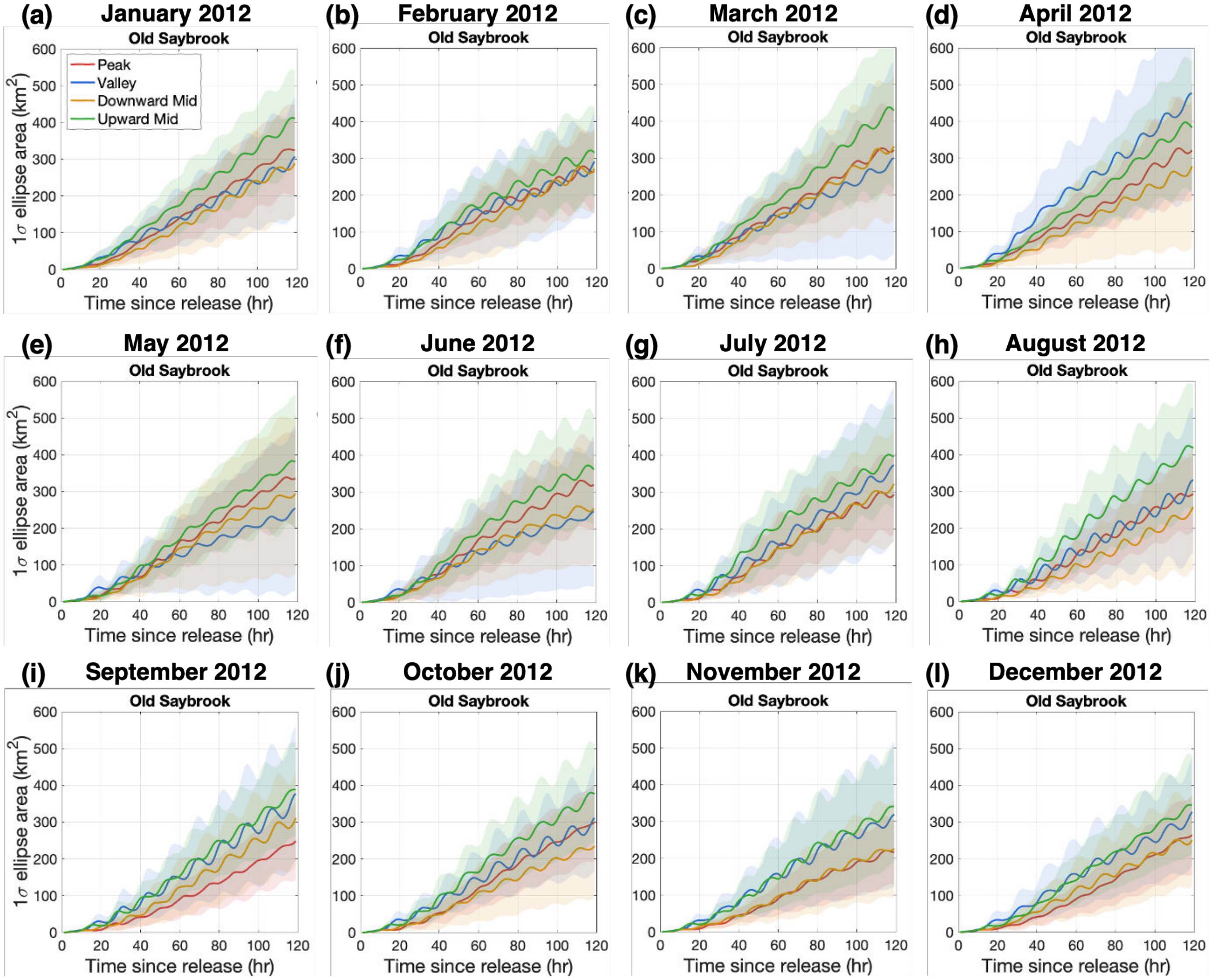


**Supplementary Fig. 13.** *Seasonal evolution of dispersion-ellipse area for Old Saybrook in 2012.* Time evolution of dispersion-ellipse area over 120 hr for (a–l) January through December 2012.

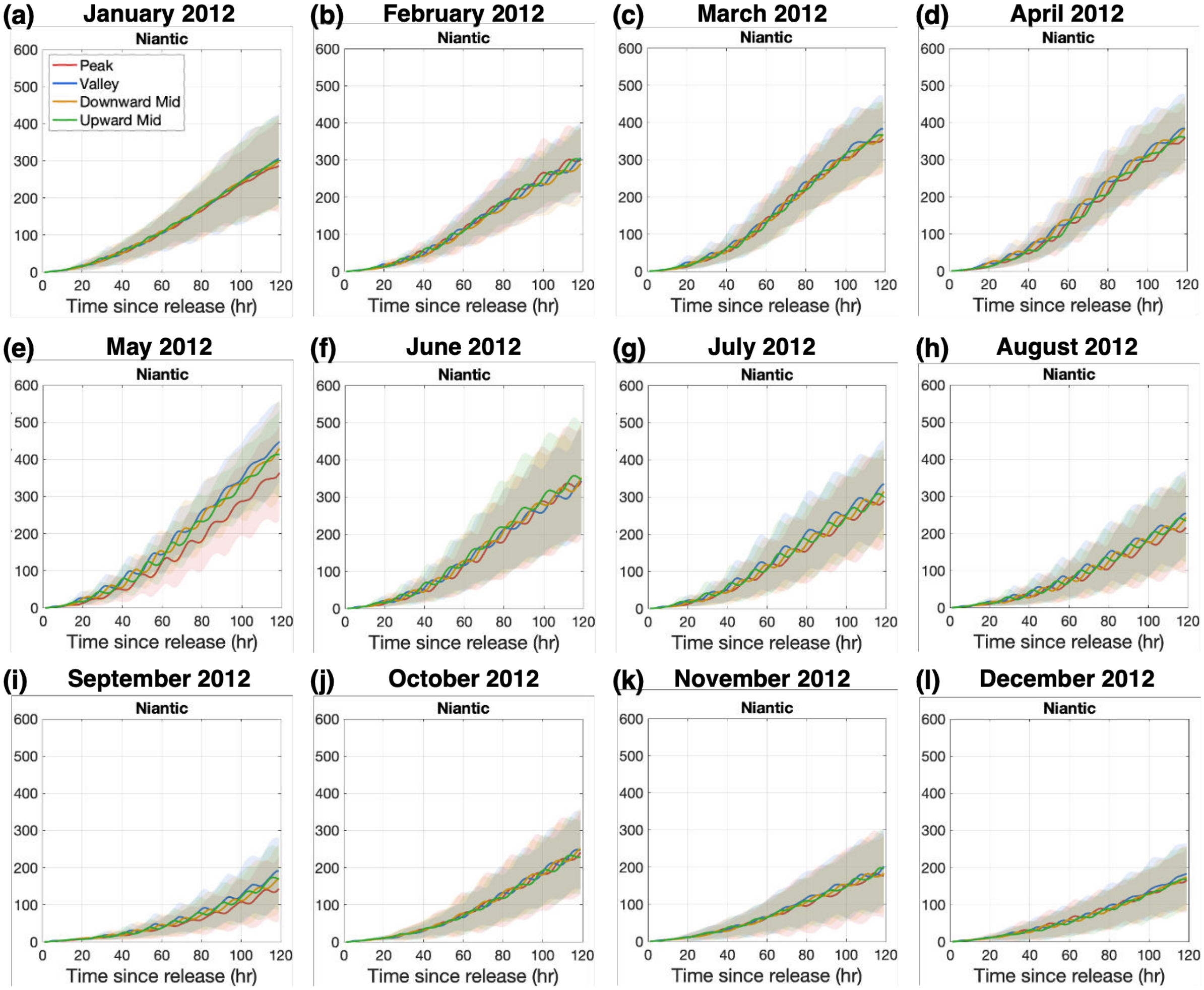


**Supplementary Fig. 14.** *Seasonal evolution of dispersion-ellipse area for Niantic in 2012.* Time evolution of dispersion-ellipse area over 120 hr for (a–l) January through December 2012.

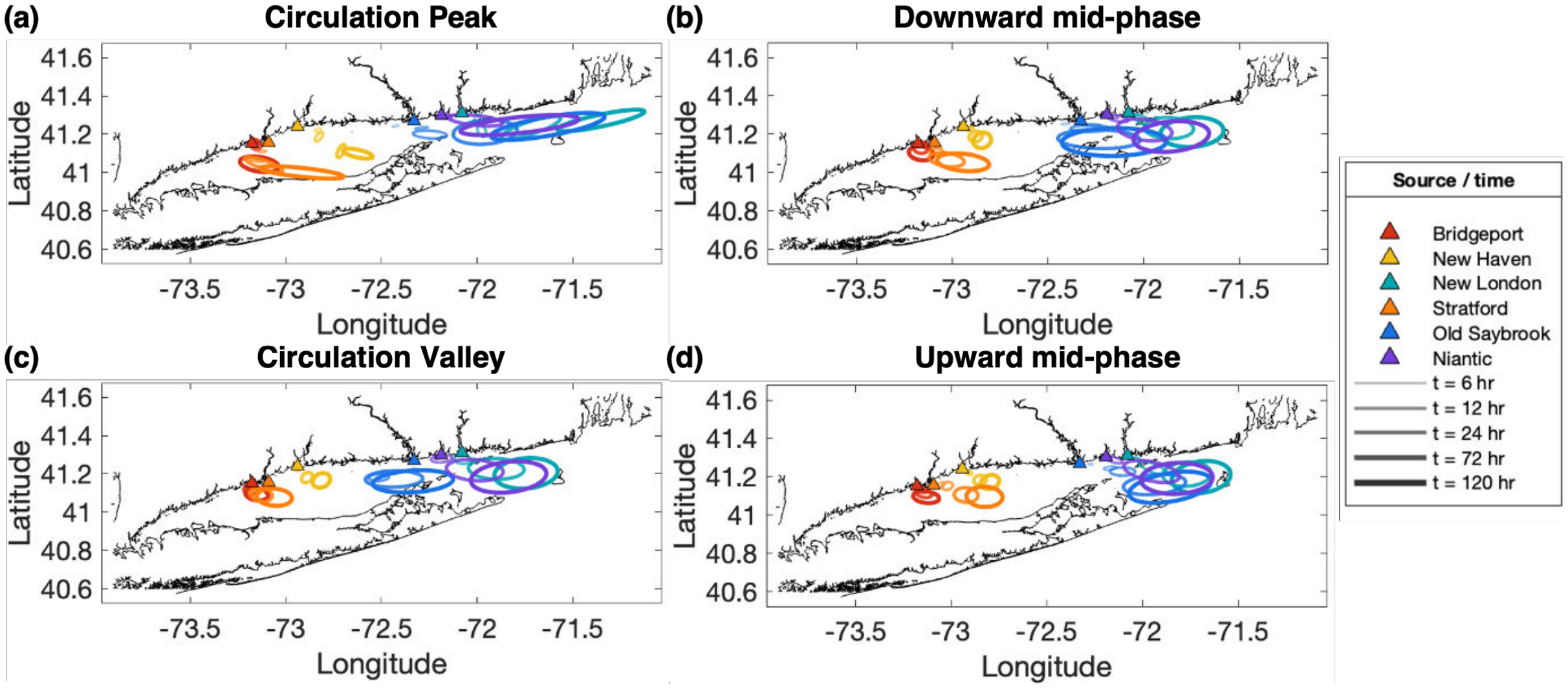


**Supplementary Fig. 15.** *Release-phase dependence of dispersion ellipses in LIS after 120 hr in April 2012.* Particle distributions from (a) circulation peak, (b) downward mid-phase, (c) circulation valley, and (d) upward mid-phase are compared for Bridgeport, Stratford, New Haven, Old Saybrook, Niantic, and New London.

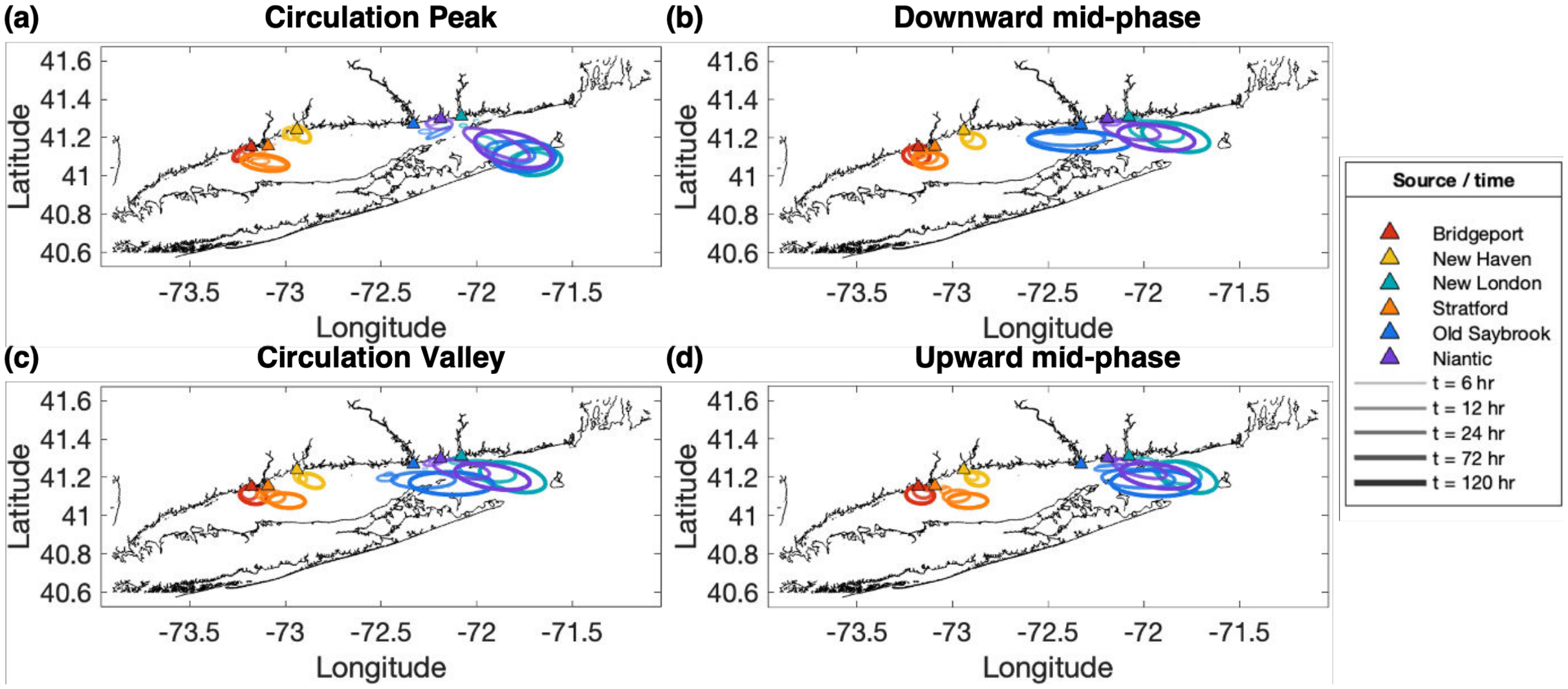


**Supplementary Fig. 16.** *Release-phase dependence of dispersion ellipses in LIS after 120 hr in July 2012.* Particle distributions from (a) circulation peak, (b) downward mid-phase, (c) circulation valley, and (d) upward mid-phase are compared for Bridgeport, Stratford, New Haven, Old Saybrook, Niantic, and New London.

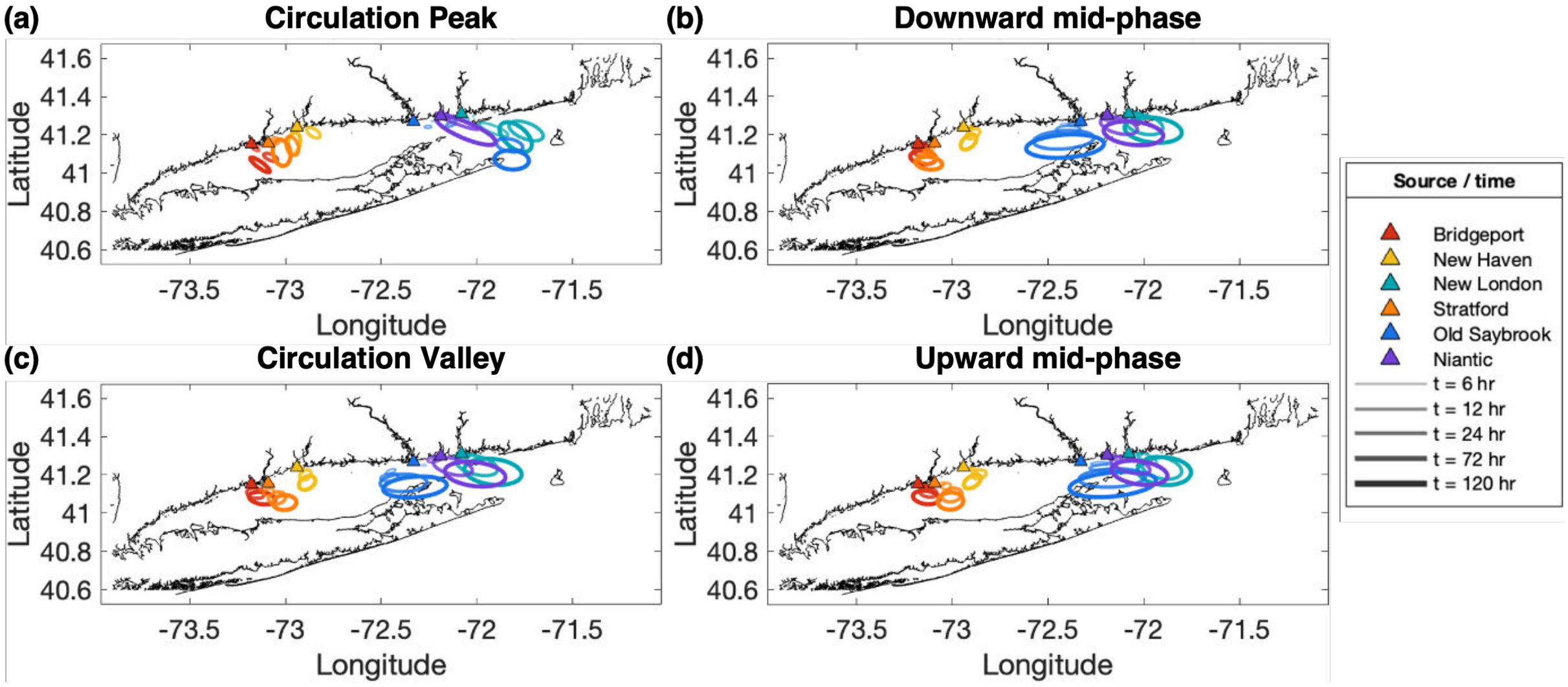


**Supplementary Fig. 17.** *Release-phase dependence of dispersion ellipses in LIS after 120 hr in October 2012.* Particle distributions from (a) circulation peak, (b) downward mid-phase, (c) circulation valley, and (d) upward mid-phase are compared for Bridgeport, Stratford, New Haven, Old Saybrook, Niantic, and New London.

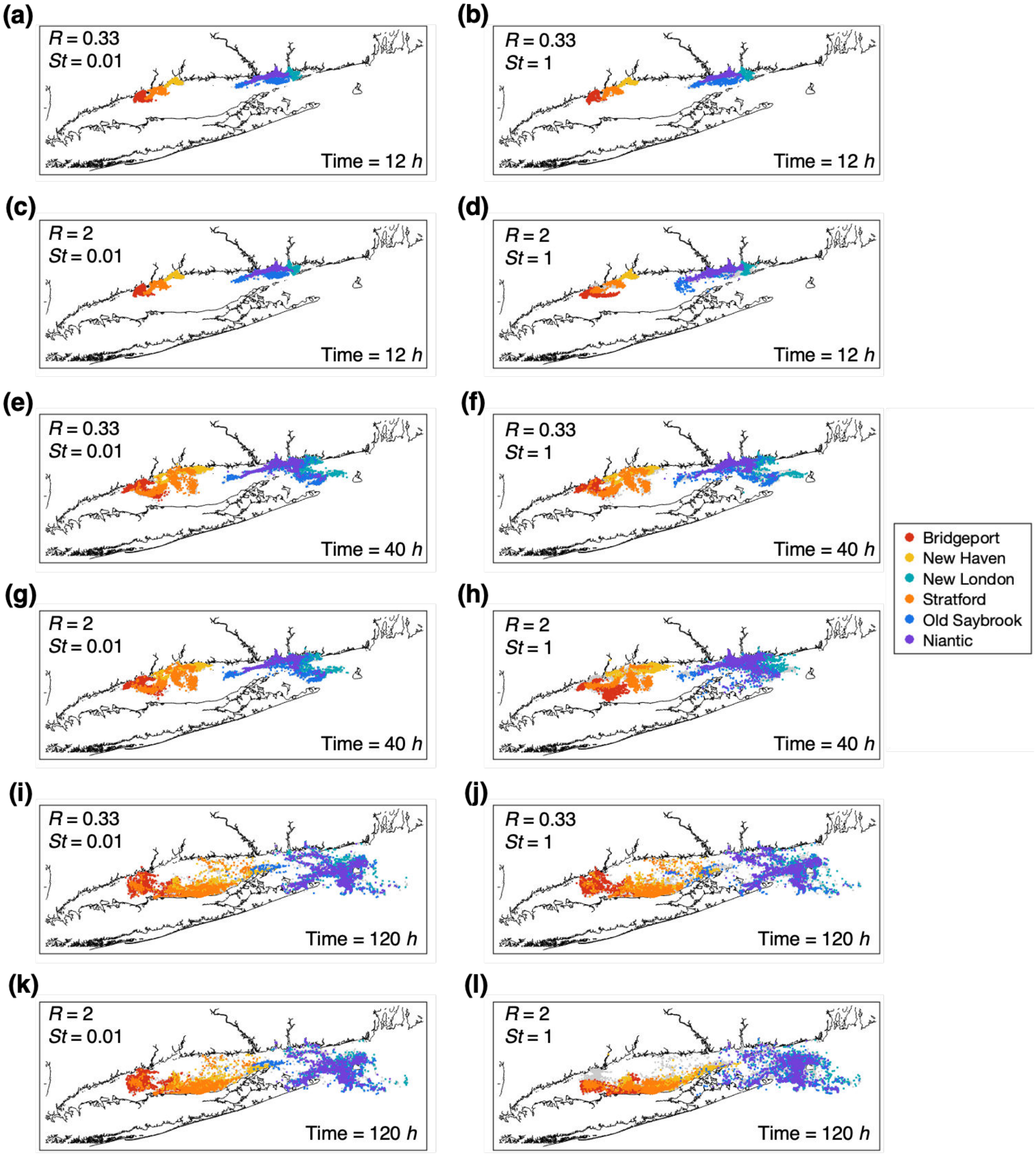


**Supplementary Fig. 18.** *Particle distribution clouds in January 2012 for representative combinations of density parameter $R$ and the Stokes number $St$ at selected times after release.* (a,e,i) $R = 0.33$, $St = 0.01$; (b,f,j) $R = 2$, $St = 0.01$; (c,g,k) $R = 0.33$, $St = 1$; and (d,h,l) $R = 2$, $St = 1$. Particle distribution clouds at time = (a-d) 12 hr, (e-h) 40 hr, and (i-l) 120 hr after release.

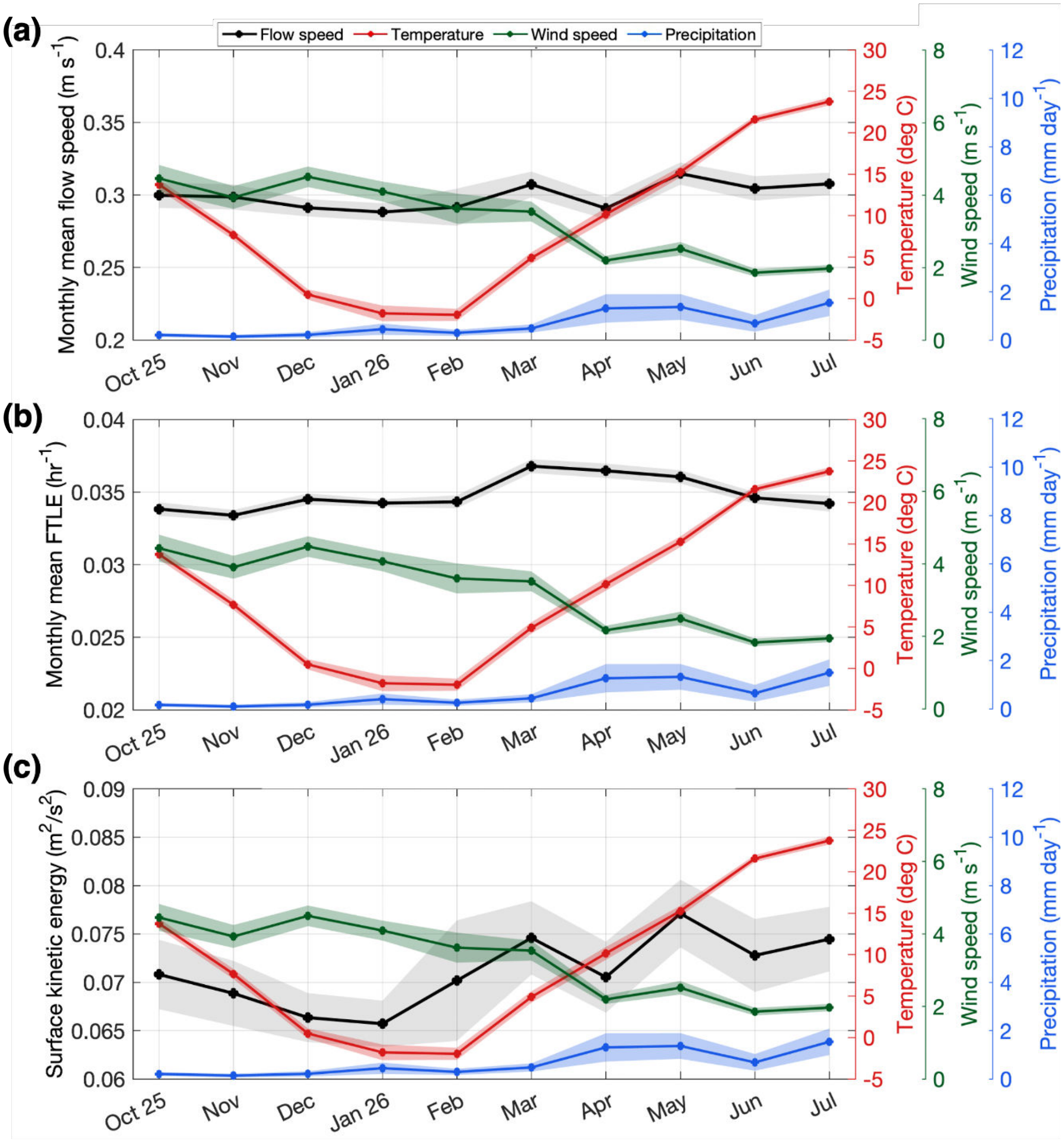


**Supplementary Fig. 19.** *Recent meteorological and hydrodynamic conditions in LIS.* Monthly LIS-wide mean (a) flow speed, (b) FTLE, and (c) surface kinetic energy, along with air temperature, wind speed, and precipitation, from October 2025 to July 2026. The shaded bands indicate the standard error of the monthly mean, calculated from daily values.

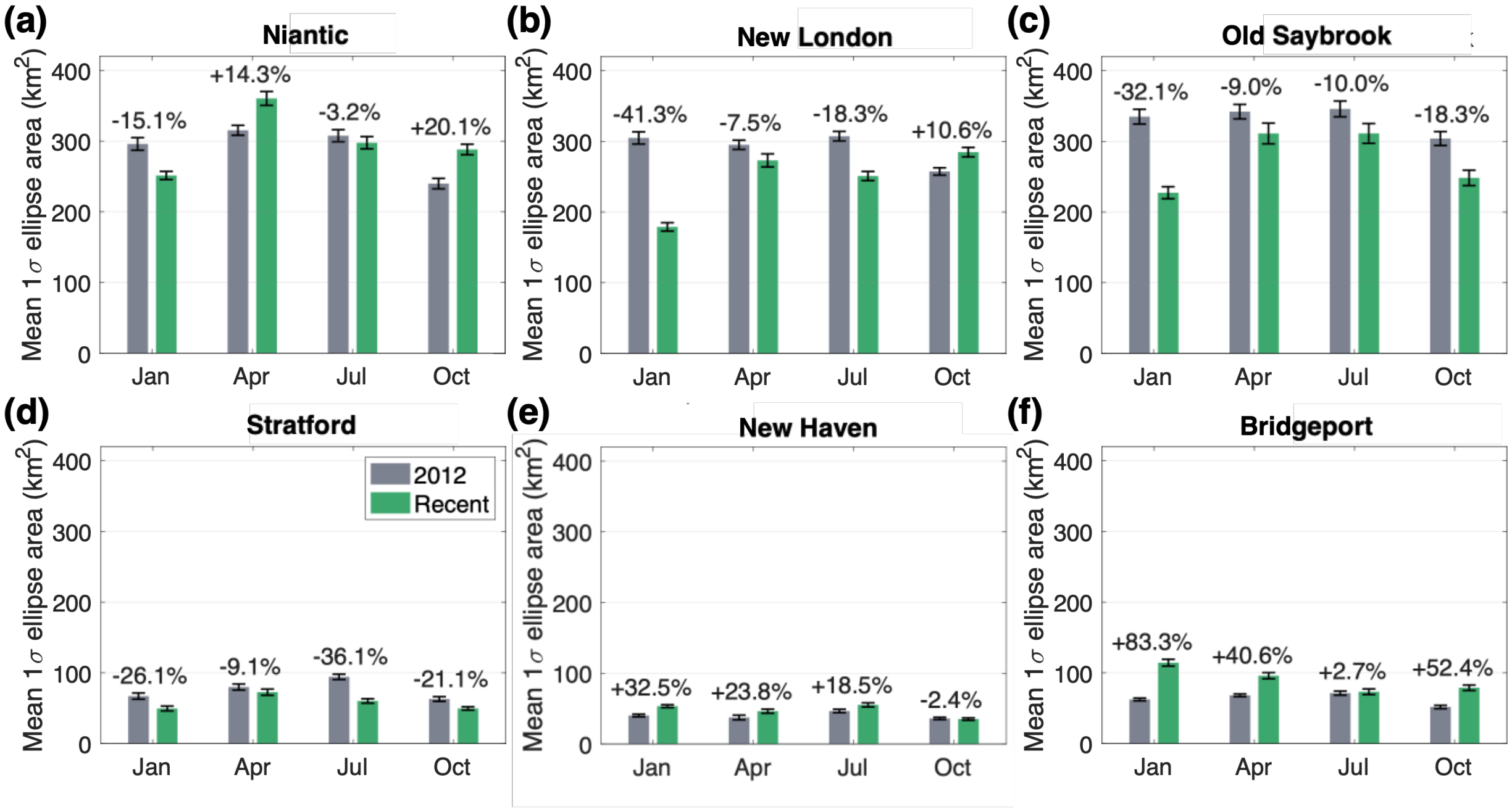


**Supplementary Fig. 20.** *Endpoint dispersion-area comparison between 2012 and recent years in LIS.* Final dispersion-ellipse areas for (a) Niantic, (b) New London, (c) Old Saybrook, (d) Stratford, (e) New Haven, and (f) Bridgeport, in January, April, July, and October 2012 are compared with the corresponding recent months (January, April, July 2026 and October 2025). Bars show the mean ellipse area across releases from all tidal phases at the final saved time, and error bars indicate the SEM. Percentages above each bar pair indicate the relative change from the 2012 baseline to the corresponding recent period.

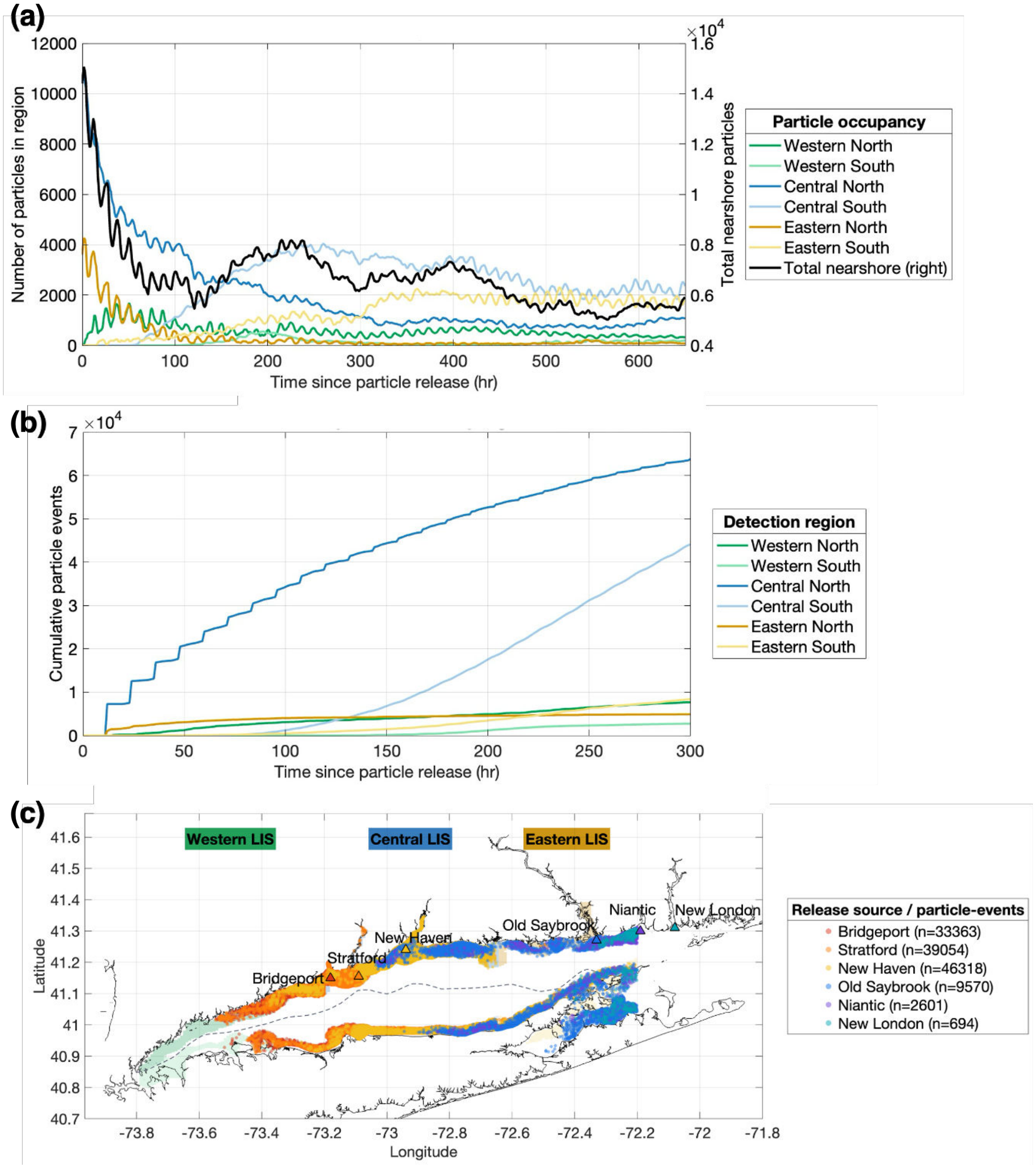


**Supplementary Fig. 21.** *Nearshore particle occupancy and cumulative particle events in LIS in 2012.* (a) Time evolution of the number of particles occupying each of the six nearshore detection regions following release. The black curve shows the total number of nearshore particles across all regions (right axis). (b) Cumulative number of particle events recorded in each nearshore detection region during the first 300 hr after release. (c) Spatial distribution of particle events overlaid on the LIS map, showing the six nearshore detection regions formed by dividing the western, central, and eastern LIS into north- and south-shore sectors. Particle events are colored according to their release source, with the total number of events from each source indicated in the legend.

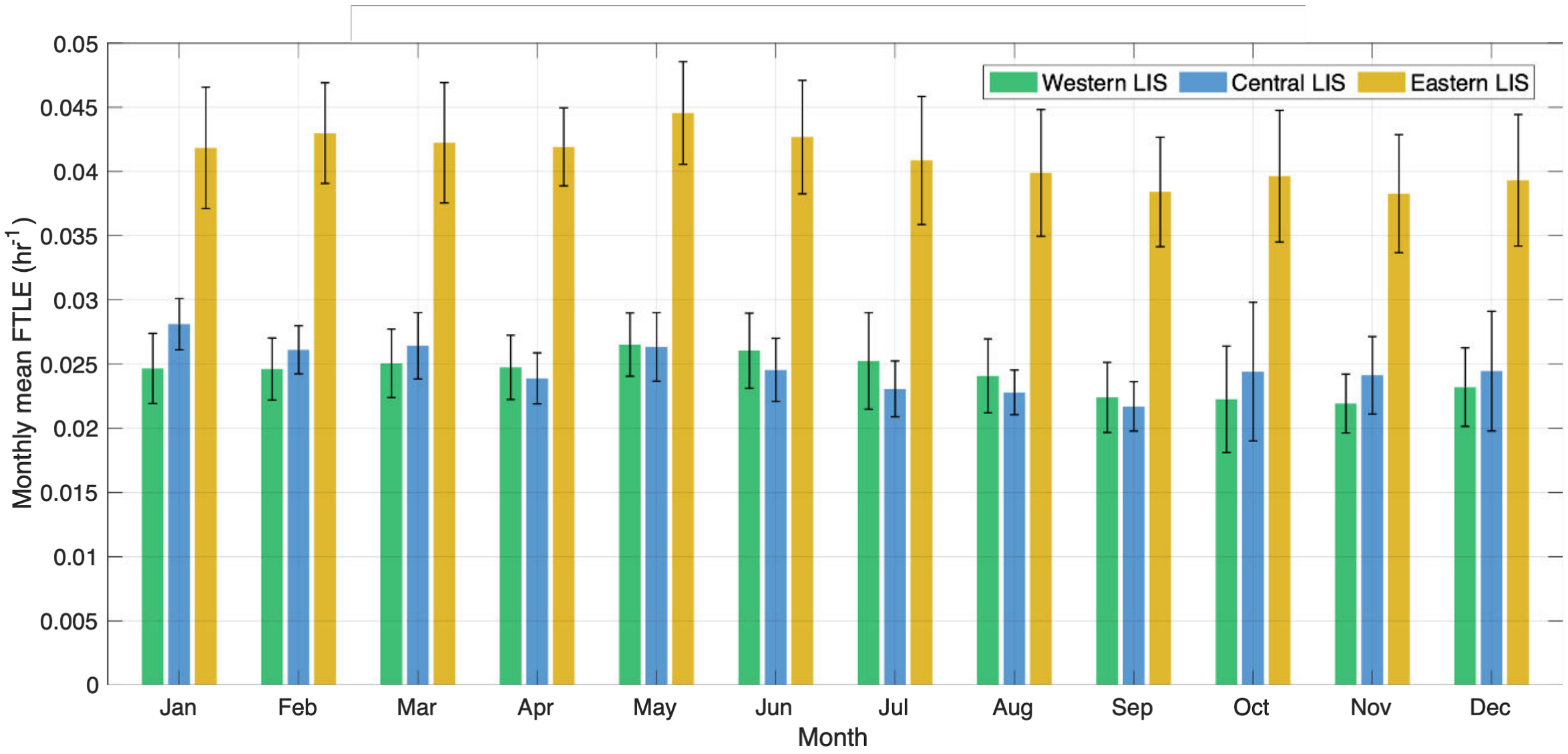


**Supplementary Fig. 22.** *Monthly variation in FTLE across LIS during 2012.* Bars show the monthly mean area-weighted FTLE for Western (green), Central (blue), and Eastern LIS (yellow). Error bars represent $\pm 1$ standard deviation among the hourly regional-mean FTLE values within each month.

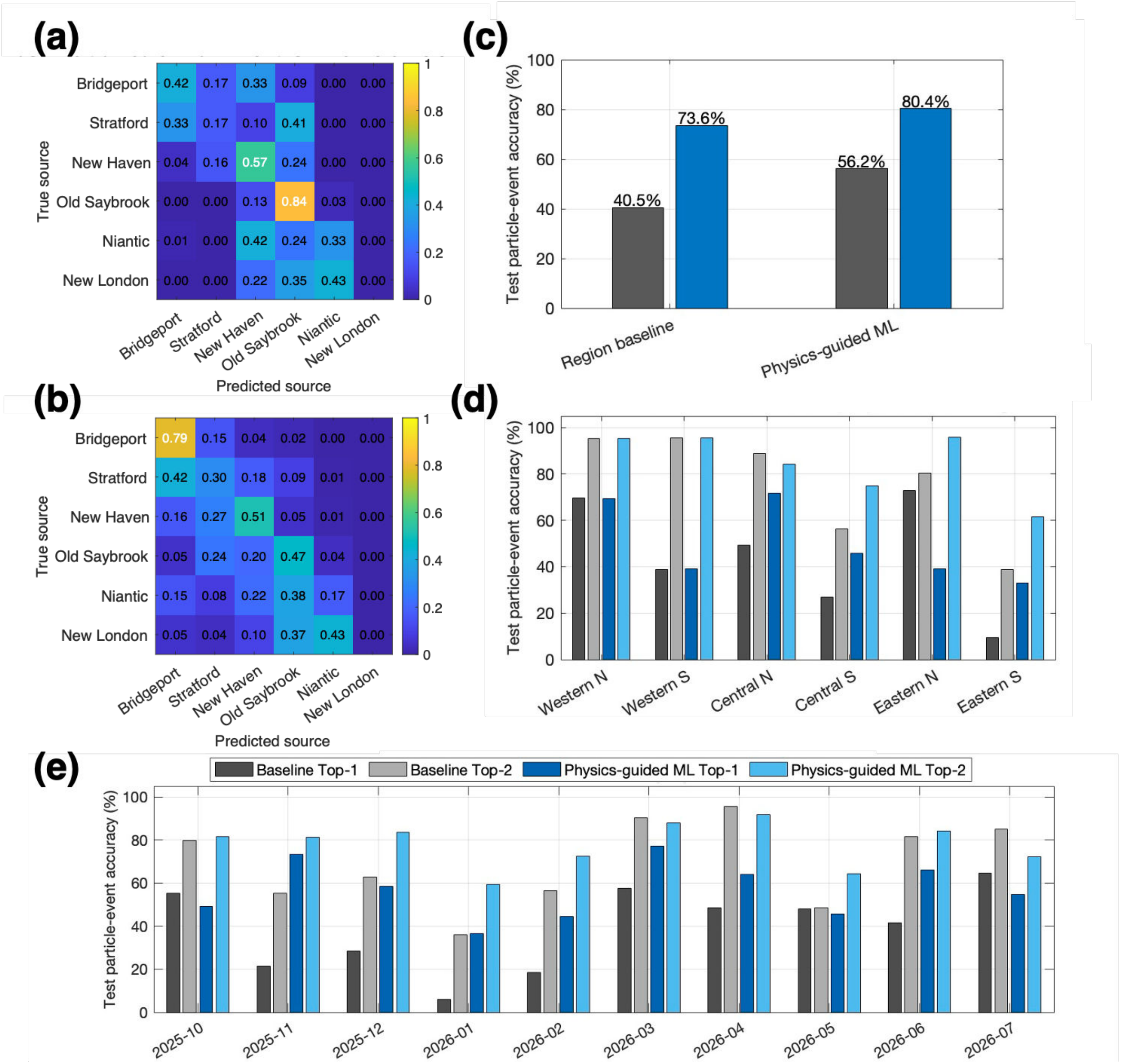


**Supplementary Fig. 23.** *Performance of physics-guided source attribution for nearshore particle events.* The region-conditioned source-probability baseline and the physics-guided supervised machine-learning classifier were trained using particle events from all months of 2012 and evaluated using events from October 2025 through July 2026. Only events detected within 300 hr after particle release were included. Panels (a) and (b) show the row-normalized confusion matrices for the baseline and physics-guided ML models, respectively; each cell represents the fraction of events from a true source (row) attributed to a predicted source (column). Panel (c) compares their overall top-1 and top-2 accuracies. Panels (d) and (e) compare model performance across particle-event detection regions and test months. Gray bars represent the baseline, blue bars represent physics-guided ML, and dark and light shades indicate top-1 and top-2 accuracy, respectively.

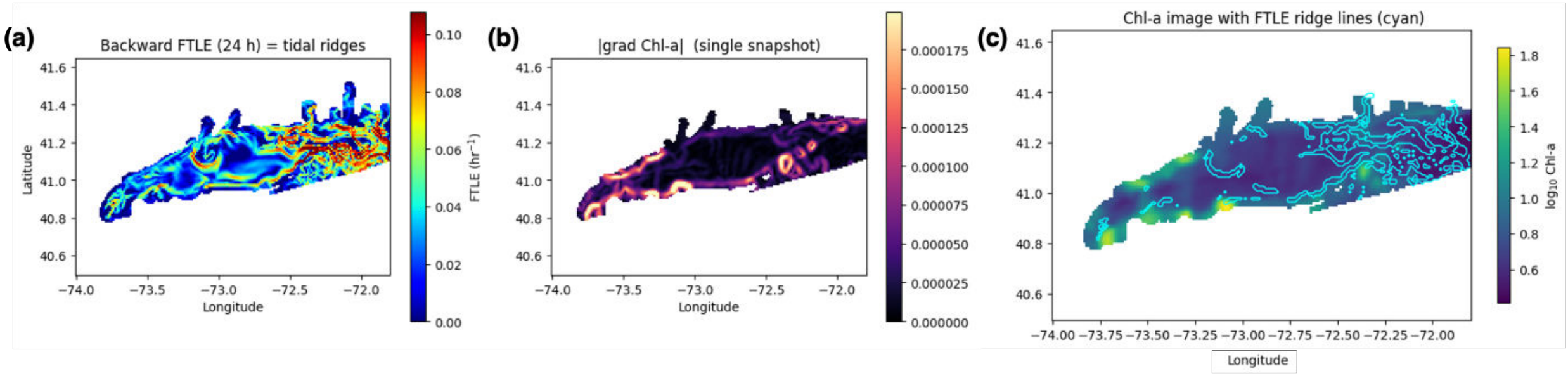


**Supplementary Fig. 24.** *FTLE tidal mixing ridges vs. satellite Chl-a fronts (2012-01-01).* (a) 24-h backward FTLE (attracting ridges). (b) $|\nabla \text{Chl-a}|$ from a daily MODIS-Aqua snapshot. (c) Chl-a image with FTLE ridge lines (cyan) overlaid; ridges trace the observed biological filaments along the eastern corridor.

# 5. Supplementary Tables

**Supplementary Table 1.** *Representative inertial parameters for selected physical and biological objects.* The density parameter is defined as $R = 2/(1 + 2\rho_p/\rho_f)$, and the Stokes number is $St = \tau_p/T_{M_2}$, where $T_{M_2} = 12.42$ hr. The listed values are hypothetical scale estimates used to provide physical context for the parameter ranges considered in the inertial-particle simulations.

| Object | $d_{\mathrm{p}}$ or $d_{\mathrm{ve}}$ | $\rho_p/\rho_f$ | $R$ | $\tau_p$ (h) | $St$ |
| --- | --- | --- | --- | --- | --- |
| 500-mL hollow plastic bottle | 103 mm | 0.02 | 1.92 | $3.01 \times 10^{-3}$ | $2.42 \times 10^{-4}$ |
| 500-mL half-full plastic bottle | 103 mm | 0.52 | 0.99 | $7.82 \times 10^{-2}$ | $6.30 \times 10^{-3}$ |
| Spherical fishing bobber | 40 mm | 0.149 | 1.54 | $3.41 \times 10^{-3}$ | $2.75 \times 10^{-4}$ |
| Foam beads | 2 mm | 0.01 | 1.96 | $5.72 \times 10^{-7}$ | $4.60 \times 10^{-8}$ |
| Plastic microfibre<br>(1 mm in length and 0.02 mm in width) | 0.084 mm | 1.40 | 0.526 | $1.42 \times 10^{-7}$ | $1.15 \times 10^{-8}$ |
| Oyster larva | 0.27 mm | 1.05 | 0.645 | $9.05 \times 10^{-8}$ | $7.29 \times 10^{-9}$ |
| Fish | 142.28 mm | 1.05 | 0.645 | 0.30 | 0.024 |


\end{document}